%% file: 0-main.tex
\documentclass{article}
\usepackage[letterpaper]{geometry}
\newcommand{\F}[1]{\mathcal{F}}

\input{packages-and-commands}
\begin{document}

\title{Fully Dynamic Exact Minimum Cut in Graphs with Low Edge Connectivity}

\author{Antoine El-Hayek\thanks{Institute of Science and Technology Austria, Klosterneuburg, Austria. email: \tt{antoine.el-hayek@ist.ac.at}}
\and Monika Henzinger\thanks{Institute of Science and Technology Austria, Klosterneuburg, Austria. email: \tt{monika.henzinger@ist.ac.at}}
\and David Rasmussen Lolck\thanks{Institute of Science and Technology Austria, Klosterneuburg, Austria. email: \tt{dlolck@ista.ac.at}}
\and Da Wei Zheng\thanks{Institute of Science and Technology Austria, Klosterneuburg, Austria. email: \tt{dzheng@ista.ac.at}}}

\date{}

\maketitle

\begin{abstract}
We present a randomized algorithm for maintaining an exact global minimum cut in a fully dynamic unweighted undirected graph on $n$ vertices. Our algorithm achieves $n^{o(1)}$ amortized update time whenever the minimum cut value remains subpolynomial in $n$. More generally, if the current minimum cut value is at most $n^\varepsilon$ for any $\varepsilon>0$, the amortized update time for an update is $n^{O(\sqrt{\varepsilon})}$. The algorithm returns the minimum cut value in constant time and reports the edges of a minimum cut in time linear in its size.

This extends the range of minimum cut values admitting subpolynomial update time beyond the $2^{\Theta(\log^{3/4-\varepsilon}n)}$ threshold achieved by the deterministic algorithm of El-Hayek, Henzinger, and Li (SODA 2026) for any fixed $\varepsilon>0$.

\end{abstract}
\clearpage
\tableofcontents

\clearpage

\input{1-Introduction}

\input{2-technical-overview}

\input{3-preliminaries}

\input{52-LocalKCut}

\input{53-ExpanderDecomposition}

\input{56-fragmenting}

\input{55-clusterdecomposition}

\input{53-bufferAndCuts}

\input{57-static}

\input{58-dynamic}

\input{54-datastructure}

\section{Acknowledgements}

Funded by the European Union. Views and opinions expressed are however those of the author(s) only and do not necessarily reflect those of the European Union or the European Research Council Executive Agency. Neither the European Union nor the granting authority can be held responsible for them.

This project has received funding from the European Research Council (ERC) under the European Union's Horizon 2020 research and innovation programme (MoDynStruct, Grant agreement No. 101019564)  \includegraphics[width=1.6cm]{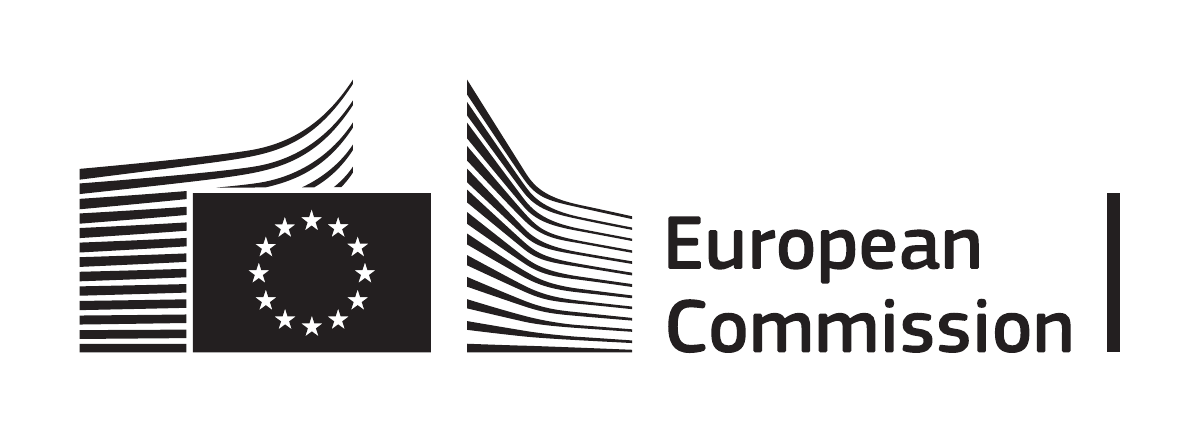} and the Austrian Science Fund (FWF) grant  \href{https://www.doi.org/10.55776/I5982}{DOI 10.55776/I5982}  and \href{https://www.doi.org/10.55776/Z422}{DOI 10.55776/Z422}. In addition, D.R.L was also supported by VILLUM Foundation Grant 54451, Basic Algorithms Research Copenhagen (BARC).

For open access purposes, the author has applied a CC BY public copyright license to any author-accepted manuscript version arising from this submission.

\section{AI methodology}
The original algorithmic ideas was developed without the use of LLM tools. ChatGPT Astra 6.3 was subsequently used to assist in the preparation of this manuscript, including editing and writing certain proofs. The authors assume full responsibility for the content.

\appendix

\input{90-correctness-static}

\bibliographystyle{plain}
\bibliography{99-bibliography}

\end{document}

%% file: packages-and-commands.tex
\usepackage{graphicx}

\usepackage{enumerate}
\usepackage{xcolor}

\usepackage{enumitem}

\usepackage{algorithm}
\usepackage{algpseudocode}

\usepackage{amsmath}
 \usepackage{graphicx}
 \usepackage{graphics}
 \usepackage{amssymb}

\usepackage{amsthm}
\usepackage{hyperref}
\usepackage{cleveref}

\usepackage[bbgreekl]{mathbbol}
\DeclareSymbolFontAlphabet{\mathbbl}{bbold}
\usepackage{amsmath}

\usepackage{thmtools, thm-restate}

\newtheorem{theorem}{Theorem}[section]
\newtheorem{definition}[theorem]{Definition}
\newtheorem{lemma}[theorem]{Lemma}
\newtheorem{corollary}[theorem]{Corollary}
\newtheorem{claim}[theorem]{Claim}
\newtheorem{observation}[theorem]{Observation}
\newtheorem{proposition}[theorem]{Proposition}

\newtheorem{algo}[theorem]{Algorithm}

\newcommand{\ceil}[1]{\left\lceil #1 \right\rceil}
\newcommand{\floor}[1]{\left\lfloor #1 \right\rfloor}
\newcommand{\union}{\cup}
\newcommand{\inter}{\cap}

\newcommand{\card}[1]{\left|#1\right|}

\newcommand{\C}{\mathcal{C}}

\newcommand{\R}{\mathbb{R}}

\newcommand{\N}{\mathbb{N}}

\newcommand{\vol}{\textbf{\textup{vol}}}
\newcommand{\invol}{\textbf{\textup{vol}}^{\textup{in}}}

\newcommand{\poly}{\mathrm{poly}}

\newcommand{\boundary}{\partial}
\renewcommand{\P}{\mathcal{P}}

\DeclareMathOperator*{\argmin}{arg\,min}
\newcommand{\PAR}[1]{\left( #1 \right)}
\newcommand{\lmin}{\lambda_{\min}}
\newcommand{\lmax}{\lambda_{\max}}

\newcommand{\pref}[1]{Property~(\ref{#1})}
\newcommand{\sref}[1]{Step~(\ref{#1})}

\newcommand{\proper}{proper }

\newcommand{\justaflag}{}
\newcommand\flag[1]{%
    \leavevmode\marginpar{%
        \raisebox{\dimexpr-\totalheight+\ht\strutbox\relax}%
        [\dimexpr\ht\strutbox+17mm][\dp\strutbox]{\expandafter\includegraphics[width=0.01cm]{#1}}%
}}

\usepackage[colorinlistoftodos,prependcaption,textsize=tiny,textwidth=30mm]{todonotes}

\newcommand{\LKCp}{\ensuremath{\mathcal{L}_p}}
\newcommand{\LKCu}{\ensuremath{\mathcal{L}_u}}
\newcommand{\LKCq}{\ensuremath{\mathcal{L}_q}}

\newcommand{\EXPp}{\ensuremath{\mathcal{E}_p}}
\newcommand{\EXPu}{\ensuremath{\mathcal{E}_u}}
\newcommand{\EXPq}{\ensuremath{\mathcal{E}_q}}
\newcommand{\EXPr}{\ensuremath{\mathcal{E}_r}}

\newcommand{\Fragt}{\ifmmode \mathcal F_t\else$\mathcal F_t${ }\fi}

\newcommand{\Statict}{\ifmmode \mathcal S_t\else$\mathcal S_t${ }\fi}
\newcommand{\mirrorp}{\ifmmode \mathcal M_p\else$\mathcal M_p${ }\fi}
\newcommand{\mirroru}{\ifmmode \mathcal M_u\else$\mathcal M_u${ }\fi}

\newcommand{\labeling}{\ell}

\newcommand{\OO}{\tilde{O}}

%% file: 1-Introduction.tex
\section{Introduction}
The global minimum cut problem finds an edge set of minimum size, called a \emph{(global) minimum cut}, whose removal disconnects the graph. 
Thus this problem captures a central notion of structural vulnerability: it quantifies the minimum ``disruption'' required to split a graph into separate connected components.
Global minimum-cut algorithms have broad practical relevance for determining network reliability, e.g.,~in communication and computer networks, for identifying bottlenecks, e.g.,~in transportation, energy, and infrastructure systems, and are used for clustering and community detection, and circuit design. As modern networks grow in size and complexity, efficient algorithms for finding and maintaining global minimum edge cuts as the graph changes become increasingly important. 

In this paper we study maintaining a minimum edge cut under edge updates, while the set of vertices remains fixed. We work in unit-weighted graphs, and for such graphs the problem of maintaining the cardinality $\lambda$ of the minimum cut is also called the \emph{fully dynamic (global) edge connectivity} problem.
Note that the static version of the problem can be solved in deterministic near-linear time~\cite{kawarabayashi2015deterministic,DBLP:journals/siamcomp/HenzingerRW20} and in polylogarithmic time per operation in the insertions-only setting~\cite{DBLP:journals/talg/GoranciHT18}.
The fully dynamic problem has also been a popular research topic~\cite{thorup2007fully,DBLP:conf/soda/GoranciHNSTW23,DBLP:conf/soda/JinST24,DBLP:conf/soda/El-HayekH026,DBLP:conf/sosa/Kenneth-Mordoch26}. Note that some of these works can only output $\lambda$ and \emph{not} an actual minimum cut, and some only work if the maximum value that  $\lambda$ ever assumes is bounded, e.g.~it has to be subpolynomial. The currently fastest algorithms that work for all possible values of $\lambda$ take time $\tilde O(\lambda^{5.5}\sqrt{n})$~\cite{DBLP:conf/soda/VosC25} or
$\tilde O(n^{12/13})$~\cite{DBLP:journals/corr/abs-2607-10689}.
The best algorithm for limited values of $\lambda$ achieves
subpolynomial update time for $\lambda \le 2^{\Theta(\log^{3/4-\varepsilon}n)}$ threshold achieved by the  algorithm of~\cite{DBLP:conf/soda/El-HayekH026} for any fixed $\varepsilon>0$.

The goal of this paper is to (1) improve this range so that the running time is $n^{o(1)}$ for all $\lambda \le n^{o(1)}$ and (2) if $\lambda$ is a polynomial in $n$ with small exponent, also improve upon the prior algorithms with are both $\Omega(\sqrt n)$. Concretely we show the following result:

\begin{restatable}{theorem}{maintheorem}
Let $G$ be an initially empty, fully dynamic unweighted undirected graph on $n$ vertices, possibly with parallel edges.
There exists a randomized data structure maintains the minimum cut in $G$ against an adaptive adversary w.h.p. that supports edge insertions and deletions with amortized update time 
\begin{itemize}
    \item $n^{o(1)}$ amortized update time if the minimum cut size never exceeds $\lambda\le n^{o(1)}$.
    \item $n^{O(\sqrt{\varepsilon})}$ amortized update time if the minimum cut size never exceeds $\lambda=n^\varepsilon$ for any $\varepsilon>0$.
\end{itemize} 
The data structure can also report the size of the minimum cut in $O(1)$ time or the edges of a minimum cut in $O(\lambda)$ time, where $\lambda$ is the current minimum cut value.
\end{restatable}

Note that our algorithm achieves both goals. For subpolynomial $\lambda$ the running time is subpolynomial, and for polynomial $\lambda$ with small exponent $\varepsilon$ the running time is $O(n^{c \sqrt{\varepsilon}})$ for some constant $c$. Thus, as long as $n^{c \sqrt{\varepsilon}} < n^{5.5\varepsilon+0.5} $ and $n^{c \sqrt{\varepsilon}} < n^{12/13}$, i.e.~$\varepsilon$ is small enough, the new algorithm improves asymptotically upon prior work.

The fully dynamic global minimum cut problem is interesting as it is one of the few fundamental dynamic graph problems that does not have an OMv-based polynomial conditional lower bound, but for which no algorithm with polylogarithmic update time is known. Our result now shows that any lower bound, if it exists, must depend on the value of cut size $\lambda$, similar to the conditional lower bound for fully dynamic vertex connectivity~\cite{DBLP:journals/corr/abs-2610-21531}.

%% file: 2-technical-overview.tex
\subsection{Technical Overview}
We will in this section go through how we achieve our main result. 
Throughout this paper we will focus on finding a \emph{minimum proper cut}, that is, a minimum cut among
all cuts of strictly positive size.
If no such cut exists, we define its value to be $+\infty$.

For connected graphs, the minimum proper cut coincides
with the minimum cut. For disconnected graphs, the minimum
cut has value zero, which can be detected using a dynamic
connectivity algorithm like \cite{holm2001poly} if the 
global minimum cut is the goal instead.

Unless otherwise stated, we use $\lambda$ to denote the
minimum proper cut value.

We are going to use a very similar structure to that of \cite{DBLP:conf/soda/El-HayekH025,DBLP:conf/soda/El-HayekH026},
though we have to be a bit more careful than in those papers. 
This is because we can no longer assume that $\lambda=n^{o(1)}$, 
as our algorithm extends to minimum cut values of size polynomial in the number of vertices.

We first consider a restricted version of the problem.
Given two positive integers $\lmin$ and $\lmax$ satisfying
$\lmin\leq\lmax\leq1.2\lmin$, we assume that
$\lambda\geq\lmin$ throughout the update sequence.
Our goal is to maintain a minimum proper cut whenever
$\lambda\leq\lmax$, and otherwise report that
$\lambda>\lmax$. 
For the global minimum cut problem, we subsequently remove this restriction by handling disconnected graphs separately and maintaining
$O(\log n)$ instances of the data structure for different ranges of minimum proper cut values, updating each instance only when needed.

\paragraph{The static approach}
The general approach we will show is that we are going to maintain a hierarchical structure over the graph. Each level $i$ of the structure can be described by a multigraph $G_i$ that has been constructed from the graph $G_{i-1}$ at level $i-1$ by contracting certain clusters of vertices, discarding self-loops. The goal is to contract in such a way that we either locate a minimum cut, or it survives the contractions.

To compute these clusters, at each level we dynamically maintain an expander decomposition. 
It has been shown that such a fully dynamic expander decomposition exists by Goranci, Räcke, Saranurak, and Tan \cite{DBLP:conf/soda/GoranciRST21}. 
Using this, %
we can bound the volume of the smaller side of the intersection between the minimum cut and the individual expanders.

The goal of the is then to further refine these clusters such 
that any minimum cut is either fully contained in one of the clusters at some level, 
or can be described as a union of clusters at that level. 
In the first case we can then locate it, while in the second case it will survive the contraction.
The idea is to locate cuts within a cluster that could prevent us from moving the entire cluster to one side of a minimum cut without increasing its value.
This motivates our use of what is called \emph{boundary-sparse} cuts.
Informally, a cut $(S,C\setminus S)$ in a cluster $C$ is boundary-sparse if both $S$ and $C\setminus S$ have sufficiently many edges leaving $C$ relative to the size of the cut.
Put more formally:

\begin{definition}[Boundary-Sparse. Def. 2.3 of~\cite{DBLP:conf/soda/HenzingerLRW24}]\label{def:sparse}
    For a set $C \subsetneq V$ and parameter $0<\delta \leq 1$, a cut $U \subsetneq C$ is $(1-\delta)$-boundary sparse in $C$ iff 
    $$
    w(U, C\setminus U)< (1-\delta) \min\{w(U, V\setminus C), w(C\setminus U, V\setminus C)\}
    $$
\end{definition}
The idea with boundary sparse cuts is that if a minimum cut $(S,V\setminus S)$ intersects some cluster $C$, then it can be shown that either $((C\cap S),C\setminus S)$ is boundary sparse in $C$, or the smallest of the cuts $(S\setminus C,V\setminus(S\setminus C))$ and $(S\cup C,V\setminus(S\cup C))$, neither of which intersects $C$ has cut value at most $\frac{1}{1-\delta}$ multiplicatively larger than the value of the cut $(S,V\setminus S)$. One has to be a bit careful here, since the resulting cut $(S\setminus C,V\setminus(S\setminus C))$ and $(S\cup C,V\setminus(S\cup C))$ might have a side that is either empty or have a cut value of zero, and hence would not be a proper cut. In this case, we show that we can recover a proper cut of sufficiently small volume in the graph where we have contracted everything outside of $C$ into a single vertex. 
By choosing $\delta$ to be sufficiently small relative to the size of the minimum cut, our algorithm is exact.

Whenever we find a boundary sparse cut, we are going to split the cluster that it lives in along this cut. So by continuously doing this, we end up in a situation where there are no longer any boundary sparse cuts, and thus we can perform the contraction safely.

To locate these cuts, we use 
the \textsc{LocalKCut} algorithm of Nalam and Saranurak~\cite{kragerlocal}, in the form given by El-Hayek, Henzinger, and Li~\cite{DBLP:conf/soda/El-HayekH025}, which is based on Karger's algorithm for minimum cuts~\cite{DBLP:conf/soda/Karger93}.
We however improve the analysis of the algorithm to extend to non-integer approximation ratios. We show that given a query vertex $v$, this algorithms can enumerate all $\beta$ approximate cuts of volume $\nu$ containing $v$ on one side in time $\tilde O(\nu^{2\beta+1})$ with high probability. This is the only place that randomness is used.
We further show that every inclusion-minimal boundary-sparse set satisfying the above cut-size and volume bounds is connected and satisfies this condition in the graph induced by its cluster for our choice of $\beta$, allowing us to enumerate all such sets.

A second point is that we also have to bound the number of edges that do not get contracted, so that we are guaranteed to make progress. We can however show that this is indeed the case, since every time we split a cluster due to a boundary sparse cut, this creates at most $O(\lmax)$ new intercluster edges, and we can bound the number of such cuts that we have to make. 

\paragraph{Making it dynamic}
First, for the work done by \textsc{LocalKCut}, we mostly do not need to do too much to make it dynamic. This is because with the running time of $\tilde O(\nu^{2\beta+1})$, this running time is affordable as long as $\nu=\poly(\lambda_{\max})n^{o(1)}$. This can be ensured by using the correct parameters for the expander decomposition.%

For the other parts, the analysis is very similar to that of \cite{DBLP:conf/soda/El-HayekH025,DBLP:conf/soda/El-HayekH026}, where we show that splitting along the boundary sparse cuts does not result in too many clusters. This means that most of the work lies in making sure that operations can be linked to the expansion of the expander decomposition.

\paragraph{The dynamic expander decomposition}
We slightly modify the dynamic expander hierarchy of Goranci, R\"acke, Saranurak, and Tan~\cite{DBLP:conf/soda/GoranciRST21} by maintaining only the first level and adjusting the expansion parameter. Doing so allows us to maintain a fully expander decompositions for any parameter of $\phi$, at cost of $2^{O(\sqrt{\log n})} = n^{o(1)}$ factors in the amortized update time and recourse.

%% file: 3-preliminaries.tex
\section{Preliminaries}\label{sec:prelims}
\paragraph{Problem Definition.}
We are given an undirected unweighted graph $G=(V,E)$, where $V$ is the set of vertices, and $E$ is the set of edges. Every vertex subset $\emptyset \subsetneq S \subsetneq V$ is also called a \emph{cut} of $G$. We denote by $\vol(S)$ the sum of the degrees of the nodes in $S$. The goal is to locate a minimum proper cut, defined as follows

We define, for every $T \subseteq V$, a cost associated with $T$, that we call the \emph{boundary-size} of $T$, or equivalently, the \emph{(cut-)size} of $T$:
$$\boundary T = \card{E(T, V\setminus T)}$$

Typically, we will use the term ``cut-size'' when $T$ is a candidate to be the minimum cut, while we will prefer the term ``boundary-size'' when $T$ is a cluster in our cluster decomposition (which is the internal data structure that we introduce later on), and thus $\boundary T$ is a value that we do not wish to compare (yet) to the cut-sizes of other cuts.

A \emph{minimum proper cut} of $G$ is a set $MC(G) \subsetneq V$ that minimizes the cut-size, while still being non-zero: $MC(G) \in \argmin_{\varnothing \subsetneq T \subsetneq V, \boundary T \neq 0}\PAR{\boundary T}$. When no valid cut exists, we define $MC(G)=\infty$. Then can happen when the number of edges is $0$.

Note that there are dynamic  algorithms with polylogarithmic time per operation that maintain the connected components of a graph (See e.g. Holm, de Lichtenberg, and Thorup~\cite{DBLP:journals/jacm/HolmLT01}).

We study the problem in the \emph{dynamic setting under edge updates}, that is, at every time step, an edge can be either inserted or deleted.

We allow parallel edges.  All our running times that include the number of edges count their multiplicities. For example, in a graph with two nodes and 3 parallel edges between them will have $m=3$.
We also allow for isolated vertices that are represented implicitly since they do not affect the minimum proper cut. Thus a $m$ edge graph has at most $2m$ explicitly represented vertices.

We assume that the number of edges at any point in time
is polynomially bounded in $n$. Updates may be chosen
adaptively based on the answers to previous queries.

Throughout the paper, with high probability (w.h.p.)
means with probability at least $1-n^{-c}$ for any fixed
constant $c>0$. Our data structures are periodically
rebuilt using fresh randomness, and we analyse their
failure probability between consecutive rebuilds.
By a union bound, the guarantees extend to any polynomial
number of updates.

\paragraph{Definitions and Notations.}

For any sets $A,B \subseteq V$, with $A\inter B = \varnothing$, we use $E(A,B)$ to denote the set of edges going from $A$ to $B$ and $w(A,B)$ to denote  $\card{E(A,B)}$.

For any subset $C \subseteq V$, $G/C$ is the graph where the set $C$ is contracted to a single node, adding parallel edges if necessary. No self-loops are allowed.

Let $H=(V_H, E_H)$ with $V_H \subseteq V$ and $E_H \subseteq E$, be a subgraph of $G$.
We define  the boundary   $\boundary_H T$ of a set $T \subseteq V_H$ to be the boundary of $T$ in $H$. If $E_H$ is not defined explicitly, by convention we mean $H$ is the subgraph of $G$ induced by $V_H$. We also identify $V_H$ and $H$.
     
A \emph{cluster} is a set of vertices that are ``highly connected''. It is defined in more detail below.

\begin{definition}[Crossing and uncrossing]
 We say that a set $S$ \emph{crosses} cluster $C$ if both $S\inter C$ and $C \setminus S$ are nonempty.
A set $S'$ \emph{uncrosses a cut $S$ in a cluster $C$} if $S$ crosses $C$ and $S'$ equals either $S\union C$ or $S \setminus C$.
\end{definition}

In \Cref{lem:clusterdecomposition} we uncross a cut $S$ within a union $C$
of clusters when $S\cap C$ is not $(1-\delta)$-boundary sparse in $C$
(see \Cref{def:sparse}). The resulting set may have boundary zero.

\begin{definition}
For any subset $U \subseteq V$, $G[U]$ is the subgraph induced by $U$, and $G[U]^r$ for $r \in \R$ is the subgraph induced by $U$ where for every 
boundary edge $\{v, x\}, v\in U, x \notin U$ we add $\ceil{r}$ self-loops to $v$. Each such loop contributes one to the degree.
\end{definition}
\begin{definition}
    The conductance of a cut $U \subsetneq V$ in the graph $G$ is $$\phi_G(U) = \frac{w(U, V\setminus U)}{\min\{\vol_G(U), \vol_G(V\setminus U)\}}.$$

A graph $G$ is a $\phi$-expander if every cut in $G$ has conductance at least $\phi$.
\end{definition}
\begin{definition}[$(\alpha, \phi)$-Boundary-Linked Expander, Definition 4.1 of~\cite{expanderhierarchy}]
    For a graph $G = (V, E)$ and parameters $\alpha, \phi \in (0,1)$ and $H\ge1$,
a set $U\subseteq V$ is an $(\alpha, \phi)$-boundary-linked expander with slack $H$ in $ G$ if the graph $ G[U ]^{\frac \alpha \phi}$ is a $\phi/H$-expander.
\end{definition}

%% file: 52-LocalKCut.tex
\section{A LocalKCut data structure}
\label{sec:localkcut}

We use the local random contraction algorithm of Nalam and Saranurak~\cite{kragerlocal}
in the form of Algorithm~2 of El-Hayek, Henzinger and Li~\cite{DBLP:conf/soda/El-HayekH025}.
We extend the analysis of their Lemma~7.1 to arbitrary real $0<\gamma\le 1$
and to multigraphs. In particular, we keep the exponent $2/\gamma$ even when
$1/\gamma$ is nonintegral. The parameter $\gamma$ only determines how many trials to run.

All boundaries and volumes in this section are measured in the graph $G$
being queried. A nonempty proper subset $S$ of $V$ is \emph{$\gamma$-extreme}
if $\boundary T>\gamma\boundary S$ for every $\varnothing\ne T\subsetneq S$.
We are going to be using the weaker guarantee instead, allowing equality,
\begin{equation}\label{eq:lkc-subsets}
    \boundary T\ge\gamma\boundary S
    \qquad\text{for every } \varnothing\ne T\subsetneq S.
\end{equation}
This includes ties between minimum cuts when $\gamma=1$.

\begin{theorem}[Randomized LocalKCut]\label{thm:localkcut}
Before preprocessing, fix $0<\varepsilon<1$ and an upper
bound $Q\in\N_+$ on the total number of LocalKCut queries
during preprocessing and until the next complete rebuild.
All instances at all levels use the same $Q$ and
$\varepsilon$ during this interval.
An instance with $\lmax,\nu\in\N_+$ and real $\beta\ge 1$ uses
$R=\ceil{\nu^{2\beta}\ln(Q\nu^{2\beta+1}/\varepsilon)}$ trials per query.
In an undirected unweighted multigraph $G$, a \emph{candidate} at $v$ is
a set $S$ containing $v$ that induces a connected subgraph and satisfies
$0<\boundary S\le\lmax$ and $\vol(S)\le\nu$. Let $\mathcal T_v$ be the
family of all candidates at $v$ satisfying \eqref{eq:lkc-subsets} for
$\gamma=1/\beta$. We call its members \emph{targets}.

There is a fully dynamic data structure with the following guarantees.
\begin{enumerate}[noitemsep]
    \item A query at $v$ returns a list $\mathcal S$ of at most $\nu R$
    candidates at $v$, counting repetitions.
    \item In every graph state, each vertex $v$ has at most
    $\nu^{2\beta+1}$ distinct targets, whether or not $v$ is queried.
    \item Let $\mathcal E_{\mathrm{LKC}}$ be the event that every query
    across all instances reports all targets at its starting vertex.
    Then $\Pr[\mathcal E_{\mathrm{LKC}}]\ge 1-\varepsilon$, even for
    adaptive updates and queries. At $v$ the targets include every candidate $S$ with
    $\boundary S\le\beta\lambda(G[C_v])$, where $C_v$ is the connected
    component of $v$ and $\lambda(G[C_v])$ is its minimum cut value
    ($+\infty$ for a singleton).
\end{enumerate}
Using a shared representation of the returned sets, the preprocessing,
per-edge update and query times are, respectively,
\[
    \LKCp=\tilde O(m+1),\qquad \LKCu=\tilde O(1),\qquad
    \LKCq=\tilde O(\nu R).
\]
Here $m$ counts edge copies and isolated vertices are represented implicitly.
For bounded $\beta$ and polynomially bounded $\nu,Q,1/\varepsilon$, the query
time is $\tilde O(\nu^{2\beta+1})$. Listing the vertices of a returned set $S$
takes $O(\card S)$ additional time.
\end{theorem}

\subsection{One trial}
In each trial let $\pi$ be a fresh uniformly random permutation of the
$m$ edge copies. Write $\pi(e)$ for the position of copy $e$, so parallel
copies have distinct ranks. At every step we use the same $\pi$ to choose
the minimum-rank edge on the current frontier $F(X)=E(X,V\setminus X)$.
\Cref{sec:lkc-implementation} shows how to generate these ranks as needed
in $\tilde O(\nu)$ total time per trial.

\begin{algo}[One trial of LocalKCut]\label{alg:lkc-trial}
    Given $G,v,\nu,\lmax$ and $\pi$, perform the following steps.
    \begin{enumerate}[noitemsep]
        \item If $\deg(v)>\nu$, stop. Otherwise set $X=\{v\}$.
        \item \label{step:lkc-test} If $F(X)=\varnothing$, report $X=C_v$
        separately and stop. If $\card{F(X)}\le\lmax$, output $X$ with
        its boundary and volume.
        \item \label{step:lkc-min} Let $e=\argmin_{f\in F(X)}\pi(f)$ and let $u$ be its endpoint
        outside $X$. If $\vol(X)+\deg(u)>\nu$, stop.
        \item Add $u$ to $X$, update $F(X)$ and return to \sref{step:lkc-test}.
    \end{enumerate}
\end{algo}

Every output is a connected prefix containing $v$. If $\vol(C_v)\le\nu$,
every trial reaches $C_v$, including when $v$ is isolated. The separate
report of this zero-boundary set is excluded from $\mathcal S$.

\subsection{Success probability}
\begin{lemma}\label{lem:localkcut-locates-extreme-cuts}
Let $G[S]$ be connected, $v\in S$, $0<c=\boundary S\le\lmax$ and
$\vol(S)\le\nu$. Suppose that \eqref{eq:lkc-subsets} holds for a real
$0<\gamma\le 1$. For $a=1/\gamma$, one trial satisfies
\[
    \Pr[S\text{ is output}]\ge\vol(S)^{-2a}\ge\nu^{-2a}.
\]
\end{lemma}

\begin{proof}
Write $s=\card S$. For $s=1$ the initial test succeeds. Suppose $s\ge 2$
and contract $V\setminus S$ to one vertex $z$. On this graph run Karger's
contraction algorithm~\cite{DBLP:conf/soda/Karger93} in the same order $\pi$,
skipping loops, until two vertices remain. Conditional on the exposed prefix,
the remaining copies are uniformly permuted. The next non-loop edge is
therefore uniform among the remaining non-loop copies.

Suppose that no edge incident to $z$ is contracted. The $s-1$ contracted
edges then form a spanning tree of $G[S]$. They all precede the first
edge of $F(S)$ in $\pi$, since that edge could never have been skipped. For every
$\varnothing\ne X\subsetneq S$ one of these edges joins $X$ to $S\setminus X$
and precedes every edge leaving $S$. Hence the local trial stays inside $S$
until it reaches $S$. All these prefixes have volume at most $\vol(S)$,
so the trial outputs $S$.

Suppose that no edge incident to $z$ has been contracted so far and
$j\ge 2$ parts of $S$ remain. Write $e_j$ for the number of edges between
these parts. Connectivity gives $e_j\ge 1$. Each part has degree at least
$c/a$ by \eqref{eq:lkc-subsets}, and exactly $c$ edges join the parts to
$z$. Summing the degrees gives $2e_j+c\ge jc/a$. Thus, conditional on
this history, the probability of another internal contraction satisfies
\begin{equation}\label{eq:lkc-step}
    \frac{e_j}{e_j+c}\ge
    \max\left\{\frac{1}{1+c},\frac{j-a}{j+a}\right\}.
\end{equation}

Set $t=\ceil{2a}$. Once at most $t$ parts remain, at most $t-1\le 2a$
contractions are needed. By the first bound in \eqref{eq:lkc-step},
the conditional probability that all of them are internal is at least
$(1+c)^{-2a}$. If $s\le t$, this proves the claim since
$\vol(S)\ge c+2(s-1)\ge c+1$.

Suppose $s>t$. For $j>t$, Bernoulli's inequality with real exponent
$2a$ gives
\[
    \frac{j-a}{j+a}
    =\left(1+\frac{2a}{j-a}\right)^{-1}
    \ge\left(\frac{j-a}{j+1-a}\right)^{2a}.
\]
By the second bound in \eqref{eq:lkc-step}, the probability of reaching
$t$ parts without contracting an edge incident to $z$ is at least
\begin{equation}\label{eq:lkc-product}
    \prod_{j=t+1}^s\left(\frac{j-a}{j+1-a}\right)^{2a}
    =\left(\frac{t+1-a}{s+1-a}\right)^{2a}
    \ge\left(\frac{a+1}{s}\right)^{2a}.
\end{equation}
Multiplying \eqref{eq:lkc-product} by the bound for the last contractions
gives
\[
    \Pr[S\text{ is output}]
    \ge\left(\frac{a+1}{s(c+1)}\right)^{2a}\ge\vol(S)^{-2a}.
\]
The last inequality follows since each vertex of $S$ has degree at least
$\max\{1,c/a\}\ge(c+1)/(a+1)$.
\end{proof}

\subsection{Answering a query}
Fix any graph state and vertex $v$. Every candidate $S$ with
$\boundary S\le\beta\lambda(G[C_v])$ is a target, since each nonempty
proper subset $T$ of $S$ satisfies
\[
    \boundary T=\boundary_{G[C_v]}T\ge\lambda(G[C_v])\ge\boundary S/\beta.
\]

By \Cref{lem:localkcut-locates-extreme-cuts} with $a=\beta$, each target
is output in one trial with probability at least $p=\nu^{-2\beta}$.
A trial outputs at most $\nu$ sets, since each vertex of a prefix with
positive boundary has degree at least one. By linearity of expectation,
\begin{equation}\label{eq:lkc-count}
    p\card{\mathcal T_v}\le
    \sum_{S\in\mathcal T_v}\Pr[S\text{ is output in one trial}]
    \le \nu.
\end{equation}

Thus \eqref{eq:lkc-count} gives the deterministic bound
$\card{\mathcal T_v}\le\nu/p=\nu^{2\beta+1}$ of \Cref{thm:localkcut}.

Number the queries in order of issue across all instances. Condition on
the history $\mathcal H$ before a query, including its graph, parameters
and starting vertex $v$. Concatenating the outputs of $R$ fresh independent
trials gives a list $\mathcal S$ of length at most
$\nu R$, counting repetitions. A fixed target is missing with probability
at most $(1-p)^R$. Taking a union bound over $\mathcal T_v$ and using
$\card{\mathcal T_v}\le\nu/p$ from \eqref{eq:lkc-count} gives
\[
    \Pr[\mathcal S\text{ misses a target}\mid\mathcal H]
    \le \card{\mathcal T_v}(1-p)^R
    \le \frac{\nu}{p}(1-p)^R
    \le \frac{\nu}{p}e^{-pR}
    \le \frac{\varepsilon}{Q}.
\]
For $1\le i\le Q$, let $F_i$ be the event that the $i$th query is issued
and misses a target. The bound holds after every history, so
$\Pr[F_i]\le\varepsilon/Q$ even when the choice of instance depends on
previous answers. A single union bound gives
\[
    \Pr[\mathcal E_{\mathrm{LKC}}^c]
    \le \sum_{i=1}^{Q}\Pr[F_i]\le\varepsilon.
\]

\subsection{Implementation}\label{sec:lkc-implementation}
We now prove the running times in \Cref{thm:localkcut}.

\paragraph{Maintaining the graph.}
Give each edge copy a distinct identifier. Store its endpoints and pointers
to its two entries in doubly linked adjacency lists. A balanced search tree
indexed by nonisolated vertices stores the list heads and degrees. A missing
vertex has degree zero. A second tree indexed by endpoint pair and copy
identifier lets us find a specified copy or any copy of a given pair.
An insertion or deletion changes two list entries, the two degrees, the
edge count $m$ and the corresponding tree records. This takes $\tilde O(1)$
time per update and $\tilde O(m+1)$ time to build from the edge list.

\paragraph{Generating the permutation.}
At the start of each trial all $m$ ranks are available. We represent the
unused ranks by an array $A[1],\ldots,A[r]$, initially $r=m$ and $A[i]=i$.
The array is implicit. A fresh, initially empty balanced search tree stores
only modified entries, and a lookup of a missing index $i$ returns $i$.

When an edge copy $e$ first enters the frontier, perform the following steps.
\begin{enumerate}[noitemsep]
    \item Choose $i$ uniformly from $\{1,\ldots,r\}$ and set $\pi(e)=A[i]$.
    \item If $i\ne r$, set $A[i]=A[r]$. Discard the entry for index $r$
    and decrease $r$ by one.
\end{enumerate}
After this operation the first $r$ positions contain each unused rank
exactly once.
Conditional on the ranks revealed so far, the next copy to enter the
frontier is determined by the graph, the current set and the adjacency
list order. Its rank under a uniform permutation is uniform among the
unused ranks, just as in the draw above. Induction therefore gives the same
distribution as choosing $\pi$ in advance, even though the edges we
inspect depend on earlier ranks.

\paragraph{Maintaining the frontier.}
Each trial keeps the marked vertices $X$ in a balanced search tree,
an array recording their order of addition, and a counter for $\vol(X)$.
All start empty or zero. For each frontier copy we store a record with its
endpoints, rank and current position in a binary min-heap. A dictionary
indexed by copy identifier and the heap both store pointers to these
records. The heap is ordered by rank. Swapping two heap entries updates
the positions in the two records in constant time.

To add a vertex $u$, first check the volume bound using its stored degree.
If it passes, mark $u$, append it to the array and increase the counter
by $\deg(u)$. Scan its adjacency list once. For each copy $e=\{u,w\}$,
\begin{itemize}[noitemsep]
    \item If $w$ is unmarked, draw $\pi(e)$ as above. Create the record
    for $e$ and insert a pointer into both the heap and the dictionary.
    \item If $w$ is marked, find the record by its identifier, remove
    the heap entry at the stored position and delete the dictionary
    entry and record.
\end{itemize}
Use the same procedure to initialise $X=\{v\}$. Each copy enters the heap
when its first endpoint is added and leaves when its second endpoint is
added. Thus after each scan the heap contains exactly $F(X)$, its size
is $\boundary X$ and its minimum gives the edge in \sref{step:lkc-min} of
\Cref{alg:lkc-trial}. We inspect the minimum without removing it, so
the next scan deletes it along with every other copy that becomes internal.

The sum of the lengths of the scanned lists is the final volume of $X$,
at most $\nu$. A rejected vertex needs only a degree lookup. Each scanned
entry causes a constant number of dictionary and heap operations, each
taking logarithmic time. In particular, at most $\nu$ ranks are drawn.
A trial thus takes $\tilde O(\nu)$ time, including initialisation and
cleanup. We count a uniform integer draw from $\{1,\ldots,r\}$ as one
operation. With fair random bits, rejection sampling gives the same bound
in expectation up to logarithmic factors.

\paragraph{Reporting the sets.}
Keep the array of vertices in order of addition for each trial. Whenever
the trial outputs a set, append its trial index, prefix length, boundary
and volume to $\mathcal S$. A set of size $k$ can be listed in $O(k)$ time
by reading the first $k$ entries of the corresponding array. Each trial
contributes at most $\nu$ vertices and $\nu$ records, so the output takes
$O(\nu R)$ space including repetitions. The total query time is
$\tilde O(\nu R)$.

\paragraph{Testing boundary sparsity.}
When querying $G[C]$, we can test the prefixes in the ambient graph $G$
within the same time bound, given the ambient degrees and $\boundary_G C$.
Maintain
\[
    d_{\mathrm{out}}(X)=\sum_{x\in X}\bigl(\deg_G(x)-\deg_{G[C]}(x)\bigr)
         =w(X,V\setminus C)
\]
by one addition per vertex. A prefix $X$ is $(1-\delta)$-boundary sparse
in $C$ precisely when
\[
   \boundary_C X < (1-\delta)\min\{d_{\mathrm{out}}(X),
                \boundary_G C-d_{\mathrm{out}}(X)\}.
\]
The left side is the frontier size and
$\vol_G(X)=\vol_{G[C]}(X)+d_{\mathrm{out}}(X)$.
Thus both tests take constant time per prefix once the degrees are available.

%% file: 53-ExpanderDecomposition.tex
\section{A Dynamic Expander Decomposition Data Structure}
\label{sec:expander}
In this section, we describe the fully dynamic expander decomposition of Goranci, Räcke, Saranurak, and Tan~\cite{DBLP:conf/soda/GoranciRST21} (full version \cite{DBLP:journals/corr/GoranciRST21}), adapted to our setting.
We begin by recalling the notion of a boundary-linked expander decomposition.
\begin{definition}[$(\alpha,\phi)$-Expander Decomposition,
adapted from Definition~4.2 of~\cite{DBLP:journals/corr/GoranciRST21}]
    For a graph $G=(V,E)$ with $m$ edges and parameters
    $\alpha,\phi\in(0,1)$ and $H\geq 1$, an
    $(\alpha,\phi)$-boundary-linked expander decomposition
    of $G$ with slack $H$ is a partition
    $\mathcal{U}=\{U_1,\ldots,U_k\}$ of $V$ satisfying
    the following properties:
    \begin{enumerate}
        \item For every $i\in\{1,\ldots,k\}$, there exists a
parameter $\phi_i\geq\phi$ such that $U_i$ is an
$(\alpha,\phi_i)$-boundary-linked expander with
slack $H$ in $G$.
        \item The total number of inter-cluster edges is at most
        $\sum_{1\leq i<j\leq k} |E_G(U_i,U_j)| \leq \OO(\phi m)$.
    \end{enumerate}
    We represent such a decomposition by a labelling
    $\labeling:E\to\{0,1\}$, where $\labeling(e)=1$ if
    and only if the endpoints of $e$ belong to distinct
    clusters.
\end{definition}
For a fully dynamic $(\alpha, \phi)$-Expander Decomposition, the \emph{recourse} of an update is the number of labels that change as a result of the update.

This expander decomposition is a building block of  \cite{DBLP:conf/soda/GoranciRST21} for their expander hierarchy with the update time.
In the full version of the paper \cite{DBLP:journals/corr/GoranciRST21}, the authors choose $\phi=2^{-\Theta(\log^{3/4}n)}$ to balance the depth of an expander hierarchy. 
Since we only require a single expander decomposition, their analysis extends to a wider range of $\phi$. We formally state the guarantees below.
\begin{theorem}[Expander decomposition adapted from Theorem 7.2 of \cite{DBLP:journals/corr/GoranciRST21}]
\label{thm:expander-decomposition}
\label{thm:expanderdecomposition}
For any parameters $0<\phi< \alpha < c/\log^3 n$, where $c$ is a sufficiently small positive constant,
there is a randomized fully dynamic data structure that maintains 
a labelling $\labeling : E \to \{0,1\}$ 
representing a $(\alpha,\phi)$-boundary-linked expander decomposition with slack $H=2^{O(\sqrt{\log n})}$ of  a graph $G$ with $n$ vertices and $m$ edges.
The data structure has the following properties:
\begin{itemize}
    \item $\EXPp = \OO(m/\phi) $ preprocessing time.
    \item $\EXPu = 2^{O(\sqrt{\log n})}/\phi^2$ amortized update time. 
    \item $\EXPr = 2^{O(\sqrt{\log n})}$ amortized recourse.
    \item $\EXPq = O(1)$ query time for computing the label $\labeling(e)$ of an edge $e\in E$.
\end{itemize}
The guarantees hold with high probability against an adaptive adversary.
\end{theorem}
\begin{proof}
We use the algorithm of Section~7.1 of \cite{DBLP:journals/corr/GoranciRST21} 
with expansion parameter $\phi$ and boundary-linkedness parameter $c/\log^3 n$. By monoticity, this also satisfies boundary-linkedness for $\alpha$.

For a single decomposition, all recursive calls use expansion parameters at least $\phi$.
The pruning levels correspond to geometrically increasing batch sizes with ratio $2^{\Theta(\sqrt{\log n})}$, so the number of pruning levels is bounded by $h=O(\sqrt{\log n})$, independently of $\phi$, 

Their analysis is unchanged for arbitrary values of $\phi$, yielding the claimed preprocessing and amortized update times, slack $H = 38^h = 2^{O(\sqrt{\log n})}$, and $\OO(\phi m)$ intercluster edges. Moreover, their recourse bound implies that the set of intercluster edges undergoes $2^{O(\sqrt{\log n})}$ amortized changes per update. Explicitly storing the edge labels allow for $O(1)$ time queries.
\end{proof}

%% file: 56-fragmenting.tex
\section{Fragmenting a Cluster}
\label{sec:fragmenting}

We first refine poorly-connected parts of $\P_1$ by permanent minimum
cuts. We then fragment each remaining part temporarily in $\P_2$.
The second step follows Lemma~6.4 of~\cite{DBLP:conf/soda/HenzingerLRW24}
and Section~5 of~\cite{DBLP:conf/soda/El-HayekH026}. We show how to
supply \textsc{Trim} with disconnected sides of cuts using randomized LocalKCut.

\subsection{Detecting small internal cuts before fragmenting}\label{sec:smallinternal}

Let $\lmin>0$ be a lower bound on every positive cut of $G$.
Take $\lmax\in\N_+$ with $\lmax\le 1.2\lmin$ and $0<\delta\le 0.04$.
For a fixed $0<\eta\le 1/2$, choose a real $\beta$ satisfying
\[
  \max\left\{1,\frac{2\lmax}{\lmin(1-\delta)}+\eta\right\}
  \le \beta\le 3.
\]
This is possible since $2\lmax/(\lmin(1-\delta))\le 5/2$.
Set $q=\floor{\lmax/\beta}$.
For connected $C\in\P_1$, write $B(C)$ for the vertices in $C$ incident to a boundary edge,
\[
  B(C)=\{v\in C:w(\{v\},V\setminus C)>0\}.
\]
We need to test only the clusters about to be fragmented. Each has
$\boundary_G C\le 6\lmax$ and lies in an expander $D$.
For $D=U_i$ in the decomposition of \Cref{sec:expander}, let
$J=G[D]^{\alpha/\phi_i}$ be its augmented graph. Each edge leaving
$D$ contributes at least one loop at its endpoint in $D$, so degrees
in $J$ dominate the corresponding degrees in $G$. For a common upper
bound $H\ge 1$ on the slack, the conductance of $J$ is at least
$\phi/H$. Throughout the algorithm we use the volume bound
$$
  \nu=\ceil{4H\lmax/\phi}.
$$
Find and Cut tests $\vol_G(S)\le\nu/4$. We use the full bound $\nu$
for LocalKCut, including the queries in mirror clusters.

Each query below counts once towards the global bound $Q$ of
\Cref{thm:localkcut}. Its cost $\LKCq$ includes all trials.
We save the answers at a leaf so that fragmentation need only add
the queries starting from pairs of vertices.

\begin{algo}[Refinement before fragmenting]\label{alg:refinebefore}
    Start with $\P_2$ agreeing with $\P_1$ on $C$.
    For a singleton or $B(C)=\emptyset$, return $(C,\emptyset)$ immediately.
    \begin{enumerate}[noitemsep]
        \item At each $v\in B(C)$, query LocalKCut with parameters $(\lmax,\nu,\beta)$
        on $G\setminus E_{\P_1}$, where the component of $v$ is $G[C]$.
        Concatenate the lists returned by these queries to form $\C$,
        retaining only $\emptyset\ne S\subsetneq C$ with $0<\boundary_C(S)\le\lmax$.
        \item Let $x=\min_{S\in\C} \boundary_C(S)$, taking $x=\infty$ for an empty list.
        If $x\le q$, choose a minimizer $S$ and split $C$ permanently into
        $S$ and $C\setminus S$ in both partitions. Mark the endpoints of the new intercluster edges as unchecked.
        Call \textsc{UpdatePartition} to apply the entire split, discard $\C$,
        and repeat on both children with fresh queries.
        \item Otherwise return $(C,\C)$ as a leaf. The caller can reuse $\C$
        in \Cref{alg:fragmenting} while $G[C]$ and its boundary edges remain unchanged.
    \end{enumerate}
\end{algo}

\begin{lemma}\label{lem:smallinternal}
    On the event $\mathcal E_{\mathrm{LKC}}$ of \Cref{thm:localkcut}, every
    split by \Cref{alg:refinebefore} is a minimum cut of $G[C]$ and both
    children are connected. Every leaf has internal minimum cut greater
    than $\lmax/\beta$, with value $+\infty$ for a singleton.
\end{lemma}
\begin{proof}
    Inductively, each visited cluster is connected and has boundary at most
    $6\lmax$. This holds initially. Write $\lambda_C=\lambda(G[C])$ for the internal minimum.
    If $\lambda_C>q$, no candidate can pass the test,
    and integrality gives $\lambda_C>\lmax/\beta$. Otherwise fix a minimum cut $(A,T)$.
    Since $G[C]$ is connected, $\lambda_C>0$. Both sides of the cut are connected, since the
    components of a disconnected side of the cut would contribute at least $2\lambda_C$ in total.
    Name the sides of the cut so that $w(A,V\setminus C)\le \boundary_G C/2$.
    Then $\boundary_G A\le \lambda_C+3\lmax\le 4\lmax$.
    Since $T\subseteq D\setminus A$ and
    $J$ contains $G[C]$, expansion gives
    \[
      \min\{\vol_{G[C]}(A),\vol_{G[C]}(T)\}
      \le \min\{\vol_J(A),\vol_J(D\setminus A)\}
      \le \frac{Hw(A,D\setminus A)}{\phi}
      \le \frac{4H\lmax}{\phi}\le\nu.
    \]
    Each side of the cut $Y\in\{A,T\}$ satisfies $w(Y,V\setminus C)=\boundary_G Y-\lambda_C\ge \lmin-\lambda_C>0$.
    Choose a side of the cut $Y$ of internal volume at most $\nu$ and a vertex
    $v\in Y\cap B(C)$. The query at $v$ returns $Y$ since it is a
    connected side of a minimum cut and $\beta\ge 1$. The cheapest candidate
    therefore has value $\lambda_C$. Both children are connected by the same
    minimum cut argument. For either child $Y$, at least $\lmin-\lambda_C$ old
    boundary edges leave the other child for $V\setminus C$. Hence
    $\boundary_G Y\le\boundary_G C-\lmin+2\lambda_C\le\boundary_G C$, proving
    the induction.
\end{proof}

We work on $\mathcal E_{\mathrm{LKC}}$ throughout the refinement analysis.
Since $\card{B(C)}\le\boundary_G C\le 6\lmax$, any $N$ visits to clusters,
including recursive visits, contribute at most $6\lmax N$ LocalKCut queries
to the global count.

\begin{lemma}\label{lem:refinecost}
    Every permanent split in \Cref{alg:refinebefore} is $(1-\delta)$-boundary
    sparse. Each child has boundary at most $\boundary_G C-\Delta$, where
    $\Delta=\lmin-2q=\Omega(\lmax)$. Per initial cluster there are $O(1)$ visits,
    $O(\lmax)$ new intercluster edges, and $\tilde O(\lmax\nu\LKCq)$ work for
    queries and checking candidates, excluding updates to the data structures.
\end{lemma}
\begin{proof}
    For either side $Y$ of a cut of size $x\le q$ used to split $C$, we have
    $w(Y,V\setminus C)\ge \lmin-x$.
    As $x\le (1-\delta)\lmin/2 < (1-\delta)(\lmin-x)$, the split is
    $(1-\delta)$-boundary sparse.
    Applying the same lower bound to the opposite side of the cut gives
    \[
       \boundary_G Y\le \boundary_G C-(\lmin-x)+x\le\boundary_G C-\Delta,
       \qquad
       \Delta\ge \frac{\lmin\eta}{2\lmax/\lmin+\eta}.
    \]
    Hence the binary recursion has depth at most $\floor{6\lmax/\Delta}=O(1)$.
    Each visit queries at most $\card{B(C)}\le 6\lmax$ vertices and cuts at most
    $q$ edges. Maintain a list of incident boundary edges per part,
    updating it when a boundary edge changes. At a split, redistribute the
    old list using membership in the chosen side of the cut and add the cut edges
    to both child lists. Given membership marks this takes $O(\lmax)$ time
    per visit. By \Cref{thm:localkcut}, each query reports at most
    $\nu R=O(\LKCq)$ candidates, counting repetitions.
    Checking one costs $\tilde O(\nu)$ since its internal volume is at most
    $\nu$ and at most $6\lmax$ further edges leave $C$.
\end{proof}

\subsection{Fragmenting the remaining clusters}\label{sec:remainingclusters}

A side of a cut with cut-value at most $\lmax$ in a leaf $C$ can be disconnected.
The choice $\beta\le 3$ ensures that it has at most two components.
Identifying one vertex from each makes the side connected for the
duration of a single query.

\begin{theorem}[Fragmenting]\label{thm:fragmenting}
    Use the parameters of \Cref{sec:smallinternal}. Let $C\in\P_1$ be
    connected, with
    \[
        \boundary_G C\le 6\lmax
        \qquad\text{and}\qquad
        \lambda_C=\lambda(G[C])>\lmax/\beta.
    \]
    With access to LocalKCut on $G[C]$, \Cref{alg:fragmenting} splits
    $C$ into connected parts $C_1,\ldots,C_k$ of $\P_2$.
    On $\mathcal E_{\mathrm{LKC}}$ these parts satisfy the following properties.
    \begin{enumerate}[noitemsep]
        \item \label{fragprop1} For every $S\subseteq C$ with
        $\vol_{G[C]}(S)\le\nu$ and $\boundary_C S\le\lmax$, there is
        a partition $\mathcal A$ of $\{C_1,\ldots,C_k\}$ such that, for
        each $A\in\mathcal A$, writing $U=\bigcup_{D\in A}D$, the set
        $S\cap U$ is not $(1-\delta)$-boundary sparse in $U$.
        In particular, this covers every such $S$ with $\vol_G(S)\le\nu$.
        \item \label{fragprop2} We have
        $k=O(\delta^{-2}\log^{O(1)}(2\card C))$ and
        $\boundary_G C_i\le\boundary_G C$ for each $i$.
    \end{enumerate}
    Computing the fragmentation on this event takes
    $\Fragt=\tilde O(\delta^{-2}\lmax\nu\LKCq)$ time.
    We charge updates to the partition data structure separately.
\end{theorem}

\begin{definition}[Query at a pair]\label{def:fragpair}
    For distinct nonadjacent $u,v\in B(C)$, identify $u$ and $v$ in $G[C]$
    and query LocalKCut at the resulting vertex with parameters
    $(\lmax,\nu,\beta)$. Lift each returned side of the cut by replacing the
    identified vertex with both $u$ and $v$. Use fresh trials for the
    query and count it once towards $Q$.
\end{definition}

The identification is local to the query. In each trial start with
$X=\{u,v\}$ of degree sum $\deg_{G[C]}(u)+\deg_{G[C]}(v)$, stopping
before scanning either list if the sum exceeds $\nu$. Otherwise mark
both vertices, insert their incident edge copies into the frontier and
continue as in \Cref{alg:lkc-trial}. Nonadjacency ensures that the two
lists share no edge copy. The edge copies, their random order, every
subsequent frontier and every prefix volume agree with those in the
identified graph. Thus \Cref{thm:localkcut} applies without rebuilding
the instance or changing either partition.

For a list $\C'$ and a vertex set $Y$, write $\C'\cap Y$ for the list
obtained by intersecting each entry with $Y$, retaining repetitions.
During \textsc{Trim} a recursive set may be disconnected. We defer the
passage to connected components until the recursion ends.

\begin{algo}[Fragmenting a leaf]\label{alg:fragmenting}
    Given $C$ as in \Cref{thm:fragmenting}, return $\{C\}$ immediately
    for a singleton or if $B(C)=\varnothing$.
    \begin{enumerate}[noitemsep]
        \item \label{frag1} Start with the list $\C$ saved by
        \Cref{alg:refinebefore}. If no list was saved, concatenate the
        answers to the queries at all $v\in B(C)$ on $G[C]$.
        \item \label{frag2} For each unordered nonadjacent pair in $B(C)$,
        add the lifted sets of \Cref{def:fragpair} to $\C$.
        \item \label{frag3} Run \textsc{Trim}$(C,\C)$. For each terminal
        $X$, output the components of $G[X]$ as parts of $\P_2$.
    \end{enumerate}
    \textsc{Trim}$(X,\C')$ performs the following steps.
    \begin{enumerate}[noitemsep]
        \item \label{trim0} (Pruning) For each $T\in\C'$,
        discard $T$ if it is not $(1-\delta)$-boundary sparse in $X$, i.e., if
        \[
            \boundary_X T\ge (1-\delta)
            \min\{w(T,V\setminus X),w(X\setminus T,V\setminus X)\}.
        \]
        This includes $T=\varnothing$ and $T=X$. If $\C'$ is now empty,
        declare $X$ terminal and return.
        \item \label{trim1} If some remaining entry $D$ satisfies
        $\boundary_X D\le 0.4\lmax$, choose any such $D$.
        \item \label{trim2} Otherwise choose an entry $D$ minimizing
        $\min\{\card D,\card{X\setminus D}\}$.
        \item \label{trim-recurse} For each child $Y\in\{D,X\setminus D\}$,
        call \textsc{Trim}$(Y,\C'\cap Y)$ using the list left after pruning.
    \end{enumerate}
\end{algo}

\subsection{Correctness}

\begin{proof}[Proof of \Cref{thm:fragmenting}, correctness]
Work on $\mathcal E_{\mathrm{LKC}}$, including the queries of
\Cref{def:fragpair}. We use the pruning argument of
\cite[Section~5.1]{DBLP:conf/soda/El-HayekH026} after proving coverage
for the weaker internal minimum of \Cref{lem:smallinternal}.

\paragraph{Coverage at the root.}
Fix $S$ as in \pref{fragprop1}. If $S$ is not $(1-\delta)$-boundary sparse in $C$,
one group containing all final parts suffices. Otherwise $S$ is nonempty
and proper, and $S\cap B(C)\ne\varnothing$. This also settles the
immediate return cases. If $G[S]$ is connected, a query at any vertex
of $S\cap B(C)$ reports $S$, since $\boundary_C S\le\lmax<\beta\lambda_C$.
The simultaneous guarantee also applies to the saved answers that
determined whether $C$ was a leaf.

If $S_1,\ldots,S_r$ are the components of a disconnected $G[S]$, then
\[
    \lmax\ge\boundary_C S=\sum_{i=1}^r\boundary_C S_i
    \ge r\lambda_C>r\lmax/\beta.
\]
Thus $r<\beta\le 3$, so $r=2$. For each $i$ we have
$\boundary_C S_i\le\lmax-\lambda_C<2\lmax/3<\lmin$.
Since $C$ is connected, $\boundary_G S_i>0$ and hence
$\boundary_G S_i\ge\lmin$. Each component therefore has a non-empty intersection with $B(C)$.
Choose $u\in S_1\cap B(C)$ and $v\in S_2\cap B(C)$. These vertices
are nonadjacent. Identifying them makes the image of $S$ connected
and preserves its volume and cut-value. Every cut of the identified
graph lifts to a cut of $G[C]$ of the same value, so its minimum cut
is at least $\lambda_C$. The query at this pair therefore reports the
image of $S$ by \Cref{thm:localkcut}, and the lifted list contains $S$.

\paragraph{Pruning.}
The parts $C_1,\ldots,C_k$ are fixed, but \pref{fragprop1} lets us group
them differently for each $S$. Follow one copy of $S$ from the root.

At each node $X$ we reach, the entry just before the pruning step
(\sref{trim0} of \textsc{Trim}) is $S\cap X$. This holds at the root
since $S\cap C=S$. If the entry survives pruning, the list is nonempty,
so $X$ splits. Whichever entry determines the split, \sref{trim-recurse}
passes $(S\cap X)\cap Y=S\cap Y$ to each child $Y$. If the chosen cut
is $D=S\cap X$ itself, the entry is all of $D$ in the call on $D$ and
empty in the call on $X\setminus D$. Both calls prune it immediately.

When \sref{trim0} removes this entry, mark $X$ and stop following it
below $X$. Other entries may still cause \textsc{Trim} to split $X$.
Every root-to-leaf path contains exactly one marked node. Pruning rules
out trivial cuts, so each split strictly decreases the set size.
Since a leaf has no entries left after pruning, the entry is removed
at the latest when we reach the leaf.

Each vertex follows a unique path, so the marked sets partition $C$.
For each marked $X$, group all final parts inside it. Further splits
and the passage to connected components only refine $X$, so
\[
    A_X=\{C_i:C_i\subseteq X\}
    \qquad\text{and}\qquad
    \bigcup_{D\in A_X}D=X.
\]
We marked $X$ because $S\cap X$ is not
$(1-\delta)$-boundary sparse in $X$. This is the condition in
\pref{fragprop1} for the union of the group, so
$\mathcal A=\{A_X:X\text{ is marked}\}$ is the required partition.

\paragraph{Boundary decrease.}
We adapt Observations~5.1--5.5 of El-Hayek, Henzinger and Li
\cite[Section~5.1]{DBLP:conf/soda/El-HayekH026}.
Let $Y,Z$ be the children of $X$ with $\card Y\le\card Z$, breaking
ties consistently, and set $x=w(Y,Z)$.

\begin{observation}[Small splits, {\cite[Observation~5.1]{DBLP:conf/soda/El-HayekH026}}]\label{obs:trim-small}
    If \sref{trim1} chooses the cut, then
    \[
        x\le 0.4\lmax\qquad\text{and}\qquad
        \max\{\boundary_G Y,\boundary_G Z\}
        \le \boundary_G X-0.04\lmin.
    \]
\end{observation}
\begin{proof}
    $x\le0.4\lmax$ follows directly from the algorithm.
    By symmetry it suffices to bound $\boundary_G Y$. As a nonempty proper
    subset of the connected cluster $C$, the set $Z$ has positive boundary,
    so $\boundary_G Z\ge\lmin$. Hence
    \[
        \boundary_G X-\boundary_G Y
        = w(Z,V\setminus X)-x
        = \boundary_G Z-2x
        \ge \lmin-0.8\lmax\ge 0.04\lmin. \qedhere
    \]
\end{proof}

\begin{observation}[Remaining splits, {\cite[Observation~5.2]{DBLP:conf/soda/El-HayekH026}}]\label{obs:trim-remaining}
    If \sref{trim2} chooses the cut, then
    \[
        x>0.4\lmax\qquad\text{and}\qquad
        \max\{\boundary_G Y,\boundary_G Z\}
        \le \boundary_G X-0.4\delta\lmax.
    \]
\end{observation}
\begin{proof}
    $x>0.4\lmax$ follows directly from the algorithm.
    By $(1-\delta)$-boundary sparsity, $w(Z,V\setminus X)>x/(1-\delta)$.
    The drop for $Y$ therefore exceeds $\delta x/(1-\delta)\ge 0.4\delta\lmax$,
    and the same holds for $Z$.
\end{proof}

Since $\boundary_G C\le 6\lmax$ and $0.04\lmin\ge\lmax/30$, every path
has $O(1)$ small splits and $O(1/\delta)$ splits in total.

\paragraph{Number of terminal sets.}
Let $c(X)$ be the maximum of $\boundary_X U$ over the entries $U$ that
survive pruning in \sref{trim0} at $X$. Set $c(X)=0$ if no entry survives.
Restriction only removes cut edges, so $c$ is nonincreasing along a
path and $c(C)\le\lmax$.
If the list is nonempty and $c(X)\le 0.4\lmax$, the call makes a small
split, even if $c(X)=0$.

Write $f(z,c,d)$ for the maximum number of terminal sets below a call
on $X$ with $\boundary_G X\le z$, $c(X)\le c$ and $\card X\le d$.
Set $f(z,c,d)=0$ if no such call exists.

\begin{observation}[Recurrence for small splits, {\cite[Observation~5.3]{DBLP:conf/soda/El-HayekH026}}]\label{obs:trim-small-recurrence}
    If a call satisfying the bounds above splits in \sref{trim1}, it
    produces at most $2f(z-0.04\lmin,c,d)$ terminal sets.
\end{observation}
\begin{proof}
    By \Cref{obs:trim-small}, each child has boundary at most $z-0.04\lmin$.
    Both children inherit the bounds $c$ and $d$, so each contributes
    at most $f(z-0.04\lmin,c,d)$.
\end{proof}

\begin{observation}[Crossing the smaller child, {\cite[Observation~5.4]{DBLP:conf/soda/El-HayekH026}}]\label{obs:trim-crossing}
    For a split in \sref{trim2}, $\card Y\le\card X/2$ and every entry
    $U$ surviving pruning at $X$ that crosses $Y$ also crosses $Z$.
\end{observation}
\begin{proof}
    The size bound follows from the choice of $Y$. If $U$ crossed only
    $Y$, then either $U$ or $X\setminus U$ would be strictly contained in
    $Y$. This contradicts the choice of a cut minimizing the cardinality
    of its smaller side in \sref{trim2}.
\end{proof}

\begin{observation}[Recurrence for the remaining splits, {\cite[Observation~5.5]{DBLP:conf/soda/El-HayekH026}}]\label{obs:trim-recurrence}
    A split in \sref{trim2} gives one of the two recursive bounds below.
    Including terminal calls and small splits, we obtain
    \[
    \begin{aligned}
        f(z,c,d)\le\max\big\{&1,\,
           2f(z-0.04\lmin,c,d)+f(z,c,d/2),\\
           &f(z,0.6c,d)+f(z-0.4\delta\lmax,c,d)\big\}.
    \end{aligned}
    \]
\end{observation}
\begin{proof}
    The first term covers terminal calls. \Cref{obs:trim-small-recurrence}
    bounds small splits by the second term. Suppose \sref{trim2} chooses
    the split. The chosen entry survived pruning at $X$, so
    $c(X)\ge x>0.4\lmax$. We distinguish two cases according to $c(Y)$.
    \begin{enumerate}[noitemsep]
        \item Suppose $c(Y)\ge 0.6c(X)>0$. The list at $Y$ is therefore
        nonempty after pruning. Choose a surviving entry $T$ with
        $\boundary_Y T=c(Y)$. By \sref{trim0}, $T$ is $(1-\delta)$-boundary
        sparse in $Y$. By \sref{trim-recurse}, $T=U\cap Y$ for some entry
        $U$ that survived pruning at $X$. Since $\varnothing\ne T\subsetneq Y$,
        $U$ crosses $Y$ and, by \Cref{obs:trim-crossing}, also $Z$. Thus
        \[
            \boundary_Z(U\cap Z)\le \boundary_X U-\boundary_Y(U\cap Y)
            \le 0.4c(X)\le 0.4\lmax.
        \]
        \sref{trim-recurse} also sends $U\cap Z$ to $Z$. To see why it
        survives pruning there, let $y=\boundary_Z(U\cap Z)$. Both sides of the cut are nonempty proper subsets of the connected cluster $C$, so each
        has boundary at least $\lmin$ in $G$ and at least $\lmin-y$ edges
        leaving $Z$. Since $y\le 0.4\lmax$, $\lmax\le 1.2\lmin$ and
        $\delta\le 0.04$, we have $y<(1-\delta)(\lmin-y)$. Hence $U\cap Z$
        is $(1-\delta)$-boundary sparse in $Z$. Thus $Z$ makes a small
        split and contributes at most $2f(z-0.04\lmin,c,d)$ by
        \Cref{obs:trim-small-recurrence}.
        The child $Y$ contributes at most $f(z,c,d/2)$ by \Cref{obs:trim-crossing}.
        \item Suppose $c(Y)<0.6c(X)$, as happens in particular when no
        entry survives pruning at $Y$. Then $c(Y)\le 0.6c$, and by
        \Cref{obs:trim-remaining} we have $\boundary_G Z\le z-0.4\delta\lmax$.
        These bounds give the two summands in the last term. \qedhere
    \end{enumerate}
\end{proof}

\paragraph{Counting paths.}
After a path goes to $Y$ twice in the second case of \Cref{obs:trim-recurrence},
the maximum cut-value is at most $0.36\lmax$, so only small splits can follow.
Encode a path to a terminal set by three binary strings, recording the
child choices separately for small splits and for each of the two cases.
The small splits use $O(1)$ bits. In the first case, going to $Y$ at
least halves the cardinality, and going to $Z$ forces a small split.
Thus this string has length $O(\log(2\card C))$ with only $O(1)$ choices
of $Z$. The second case uses $O(1/\delta)$ bits with at most two choices
of $Y$. Pad the first case with choices of $Y$ and the second with
choices of $Z$ up to their length bounds. The current node determines which string
to read, so decoding stops at the correct terminal set. Counting the
possible positions of the exceptional choices gives
$O(\delta^{-2}\log^{O(1)}(2\card C))$ terminal sets.

\paragraph{Connected parts.}
If a terminal set $X$ is disconnected, its components $D$ have no
edges between them. Hence
\[
    \sum_D\boundary_G D=\boundary_G X\le\boundary_G C\le 6\lmax.
\]
Each summand is at least $\lmin$, so $X$ gives at most
$\floor{6\lmax/\lmin}\le 7$ parts. Grouping the components of each
terminal set together preserves every union used in \pref{fragprop1}.
This proves \pref{fragprop2}.
\end{proof}

\subsection{Running time and partition updates}

\begin{proof}[Proof of \Cref{thm:fragmenting}, running time]
After the immediate return cases, there are at most $6\lmax$
starting vertices and $\binom{6\lmax}{2}$ pairs. Reusing the saved list leaves only the
pair queries. Skip a pair if the degree sum exceeds $\nu$. Otherwise
scanning the two lists to check nonadjacency takes $O(\nu)$ time.
The total query work is $\tilde O(\lmax^2\LKCq)$, which is at most
$\tilde O(\lmax\nu\LKCq)$ since $\nu\ge\lmax$.

To bound the cost of processing the answers we sharpen the list bound
of \Cref{thm:localkcut} on these leaves. Every vertex of $G[C]$ has
degree at least $\lambda_C>\lmax/\beta$, and this remains true after
identifying a nonadjacent pair. A trial of volume at most $\nu$ thus
visits at most $\beta\nu/\lmax$ vertices and reports at most as many
prefixes. With $R$ trials per query, the combined list has length
\[
    O\left(\lmax^2 R\,\frac{\beta\nu}{\lmax}\right)
    = O(\lmax\nu R),
\]
including the saved entries and all repetitions.

Store the cardinality and boundary size of $C$ with its part record
in \Cref{thm:datastructure}. During \textsc{Trim}, maintain these
counts for each recursive set $X$ and use a temporary dictionary
to record changes in vertex membership. Every entry $D$ is a subset of a lifted or original side of a cut, so
$\vol_G(D)\le \nu+\boundary_G C\le\nu+6\lmax=O(\nu)$.
Mark $D$ and scan its incident edges to compute $x=\boundary_X D$
and $a=w(D,V\setminus X)$. The other external count is
$\boundary_G X-a$. These counts determine whether $D$ is
$(1-\delta)$-boundary sparse in $X$ and give the child boundaries
$a+x$ and $\boundary_G X-a+x$. When splitting, move the
vertices of $D$ to a new set, keeping the old identifier for $X\setminus D$.
Use the marks to restrict each surviving list entry to both children.
This takes $\tilde O(\nu)$ per entry, including the two intersections.
No scan of the whole complement is needed.

Each call therefore takes $\tilde O(\lmax\nu\LKCq)$ time. The binary
recursion has fewer than twice as many calls as terminal sets, proving
the stated bound. Record the edges between children at each split.
Labelling these edges as fragmented at the end gives exactly the
connected components of the terminal sets in $\P_2$.
\end{proof}

\begin{lemma}\label{lem:undo-fragmenting}
    For a leaf $C$ of \Cref{alg:refinebefore}, at most one final part
    has volume in $G$ greater than $\nu$. Before changing $C$ or its
    incident edges, its fragmentation can be undone by merging parts of
    volume at most $\nu$ into a growing connected part.
\end{lemma}
\begin{proof}
    Use the augmented expander $J$ of $D$ from \Cref{sec:smallinternal}
    at the time of fragmentation. Suppose that two final parts each
    have volume greater than $\nu$. For any $Y\subseteq C$ containing
    one part and disjoint from the other, expansion gives
    \[
        \boundary_G Y\ge w(Y,D\setminus Y)
        \ge\frac{\phi}{H}\min\{\vol_J(Y),\vol_J(D\setminus Y)\}
        >\frac{\phi}{H}\nu\ge 4\lmax .
    \]
    If the parts first separate at a split of $X$ into $Y,Z$, this
    holds for both children. But
    $\boundary_G Y+\boundary_G Z=\boundary_G X+2w(Y,Z)\le 8\lmax$.
    If they belong to the same terminal set, their boundaries sum to
    at most $6\lmax$, also a contradiction.

    Start with a largest part by volume. Contracting the parts in $G[C]$
    gives a connected graph. Visit it in breadth-first order, merging
    each new part into the growing part. Each absorbed part still has its
    original volume, at most $\nu$, as required by \Cref{thm:datastructure}.
\end{proof}

%% file: 55-clusterdecomposition.tex
\section{The Cluster Decomposition and the Cluster Hierarchy}
\label{sec:hierarchy}

In this section, we use the cluster hierarchy of~\cite{DBLP:conf/soda/El-HayekH026}
and prove the uncrossing property for the decomposition in \Cref{thm:fragmenting}. The goal is show our decomposition of the clusters maintains at least one minimum cut.

\paragraph{Choice of parameter values.}
We use the parameters of \Cref{sec:smallinternal}. In particular,
$0<\delta\le 0.04$, $\lmax\le 1.2\lmin$ and $0<\phi<\alpha<1$.
We use the same upper bound $H\ge 1$ on the slack and the same volume
bound $\nu$ at every level.

\subsection{Cluster Decomposition}

\begin{definition}[Pre-Cluster Decomposition]\label{def:clusterdecomposition}
 An $(\alpha,\phi,H,\lmax,\lmin,\delta)$-\emph{pre-cluster decomposition}
 of a graph $G$ in which every positive cut has value at least $\lmin$
 is a partition $\{C_j\}_{j\in[\ell]}$ of its vertex set.
 Moreover, that partition satisfies, for each $j \in [\ell]$:
    \begin{enumerate}[label=\roman*., noitemsep]
        \item $C_j$ is connected.
        \item \label{inanexpander} $C_j$ is contained in a part of an
            $(\alpha,\phi)$-boundary-linked expander decomposition of $G$
            with slack at most $H$.
        \item $C_j$ satisfies either:
        \begin{enumerate}
            \item \label{easycondition} it contains no $(1-\delta)$-boundary sparse cut $S \subsetneq C_j$ with $\boundary_{C_j} S \le \lmax$ and $\vol_G(S) \le \nu/4$, or
            \item \label{hardcondition} it satisfies $\boundary C_j \le 6\lmax$.
        \end{enumerate}
    \end{enumerate}
\end{definition}

\begin{definition}[Cluster Decomposition]
    Let $\P_1$ be an $(\alpha,\phi,H,\lmax,\lmin,\delta)$-pre-cluster
    decomposition. A corresponding \emph{cluster decomposition} $\P_2$ refines $\P_1$.
    Each $C\in\P_1$ is either kept whole and satisfies
    Condition~\ref{easycondition}, or it satisfies the hypotheses of
    \Cref{thm:fragmenting} and is replaced by connected parts satisfying
    both properties of that theorem. The permanent splits of
    \Cref{alg:refinebefore} belong to $\P_1$.
\end{definition}

\begin{definition}
    A \emph{local cut} is a cut of volume at most $\nu$ in the graph in which we find it.
\end{definition}

Local cuts are central in our analysis, as they are easier to find and maintain than non-local cuts.
To deal with the local cuts, we introduce \emph{mirror clusters}, one for each $C\in\P_1$.

\begin{restatable}[Mirror Clusters, Graphs and Cuts]{definition}{mirrorclusters}\label{def:mirrorclusters}
    The {\em mirror cluster} $C'$ of a cluster $C$ in graph $G$ is the graph $G/(V\setminus C)$, that is, the graph where all nodes outside of $C$ have been contracted into one node. We call this an \emph{outside vertex}.
    We denote this node by $z_C$ and omit it when $\boundary_G C=0$.

    A {\em mirror graph} $G_{\P_1}$ of $G$ according to partition $\P_1$ is the disjoint union of the mirror clusters of the clusters in $\P_1$.

    Let $v$ be a vertex of the mirror graph, possibly an outside vertex,
    and let $C'_v$ be its mirror cluster. Given $\nu$ and $\lmax$, we call
    a nonempty set $S\subsetneq C'_v$ \emph{eligible} if
    $0<\boundary_{C'_v}S\le\lmax$ and $\vol_{C'_v}(S)\le\nu$.
    A \emph{mirror cut} $S_v$ of $v$ is an eligible cut of smallest
    cut-value among those containing $v$. If none exists, the minimum
    is $+\infty$ and there is no witness.
\end{restatable}

A mirror cut $S_v$ may contain $z_C$ even when $v\in C$, since its complement
can have volume larger than $\nu$. A cut in $C'$ lifts to a cut of the
same value in $G$ by replacing $z_C$, if present in the chosen side of the cut,
by $V\setminus C$.

As shown in \Cref{sec:mirrorcuts}, we can find a minimum eligible cut
by running LocalKCut on the mirror graph.

\begin{restatable}[Cluster Decomposition Uncrossing]{proposition}{clusterdecomposition}\label{lem:clusterdecomposition}
    Let $\P_1$ be an $(\alpha,\phi,H,\lmax,\lmin,\delta)$-pre-cluster
    decomposition of $G$ and let $\P_2$ be a corresponding cluster decomposition.
    For every minimum proper cut $S$ of value $\lmin\le\lambda\le\lmax$,
    there exists a proper cut $S'$ of value at most
    $\lambda/(1-\delta)\le(1+2\delta)\lambda$ such that either
    \begin{enumerate}[noitemsep]
        \item $S'$ is a cut of $G$ that crosses no cluster of $\P_2$, or
        \item $S'$ is a local cut in the mirror cluster $C'$ of some $C\in\P_1$.
    \end{enumerate}
    If $\delta\lambda\le 1/2$, then $S'$ has value $\lambda$ and in
    the second case is a mirror cut of every vertex it contains.
\end{restatable}
We first bound the volume of a smaller side inside each pre-cluster.

\begin{lemma} \label{lem:bounded-size-cuts}
    Let $\P_1$ be an $(\alpha,\phi,H,\lmax,\lmin,\delta)$-pre-cluster
    decomposition of $G$. For every $S\subseteq V$ and $C\in\P_1$,
    \[
        \min\{\vol_G(S\cap C),\vol_G(C\setminus S)\}
        \le \frac{H\boundary_G S}{\phi}.
    \]
\end{lemma}
\begin{proof}
    Let $D=U_i$ be the expander part containing $C$ and
    $J=G[D]^{\alpha/\phi_i}$ its augmented graph as in \Cref{sec:smallinternal}.
    Each edge leaving $D$ contributes at least one self-loop to $J$,
    so degrees in $J$ dominate the corresponding degrees in $G$.
    Since $J$ has conductance at least $\phi_i/H\ge\phi/H$, we have
    \begin{align*}
        \min\{\vol_G(S\cap C),\vol_G(C\setminus S)\}
        &\le \min\{\vol_J(S\cap D),\vol_J(D\setminus S)\}\\
        &\le \frac H\phi w(S\cap D,D\setminus S)
        \le \frac{H\boundary_G S}{\phi}.
    \end{align*}
    The self-loops contribute to the volumes and never cross the cut.
\end{proof}

\begin{proof}[Proof of \Cref{lem:clusterdecomposition}]
    Let $S$ be a minimum proper cut of value $\lambda$ and let
    $C_1,\ldots,C_t\in\P_1$ be the clusters crossed by $S$.
    Write $S_i=S\cap C_i$ and $\lambda_i=\boundary_{C_i}S_i$.
    Then $\sum_i\lambda_i\le\lambda$, since we count only cut edges
    internal to the clusters.

    Let $C_{i,1},\ldots,C_{i,r_i}$ be all the parts of $\P_2$ in $C_i$.
    For each $C_i$, let $T_i$ be the side of smaller volume in $G$ among
    $S_i$ and $C_i\setminus S_i$. By \Cref{lem:bounded-size-cuts},
    \[
        \vol_{G[C_i]}(T_i)\le\vol_G(T_i)\le H\lambda/\phi\le\nu/4,
        \qquad \boundary_{C_i}T_i=\lambda_i\le\lmax.
    \]
    If $C_i$ is kept whole by Condition~\ref{easycondition}, then $T_i$
    is not $(1-\delta)$-boundary sparse in $C_i$ and we use a single
    group consisting of $C_i$. Otherwise, apply \pref{fragprop1} of
    \Cref{thm:fragmenting} to $T_i$ to group all the fragments of $C_i$.

    In either case we obtain a partition $\mathcal A_i$ of
    $\{C_{i,1},\ldots,C_{i,r_i}\}$. For every $A\in\mathcal A_i$, let
    $D_A=\bigcup_{C_{i,j}\in A} C_{i,j}$. Since $T_i\cap D_A$ is not
    $(1-\delta)$-boundary sparse in $D_A$, the same holds for $S\cap D_A$
    by symmetry. Thus
    \[
        \min\{w(S\cap D_A,V\setminus D_A),w(D_A\setminus S,V\setminus D_A)\}
        \le \frac{w(S\cap D_A,D_A\setminus S)}{1-\delta}.
    \]

    For each $D_A$ crossed by $S$, choose $\hat S_A$ from $S\cap D_A$
    and $D_A\setminus S$ to attain the minimum on the left. Fix these
    choices and start with $\hat S=S$. Process the crossed groups in any
    order. For each such group move $\hat S_A$ to the opposite side of
    the current cut by setting $\hat S\gets\hat S\triangle\hat S_A$.
    We call this operation uncrossing. It puts all of $D_A$ on one side.
    Since the groups are disjoint, earlier moves leave both sides within
    $D_A$ and their numbers of edges to $V\setminus D_A$ unchanged.
    We remove every cut edge inside $D_A$ and add at most
    $w(\hat S_A,V\setminus D_A)$ cut edges. The increase is at most
    \[
        w(\hat S_A,V\setminus D_A)-w(S\cap D_A,D_A\setminus S)
        \le \frac{\delta}{1-\delta}w(S\cap D_A,D_A\setminus S).
    \]
    The internal cut edges of distinct groups are disjoint, so
    \[
        \sum_i\sum_{A\in\mathcal A_i} w(S\cap D_A,D_A\setminus S)
        \le \sum_i\lambda_i\le\lambda.
    \]
    Hence after uncrossing any subset of the crossed groups, in any order,
    \[
        \boundary_G\hat S\le\lambda+\frac{\delta}{1-\delta}\lambda
        =\frac{\lambda}{1-\delta}\le(1+2\delta)\lambda.
    \]

    After all uncrossings, $\hat S$ crosses no cluster of $\P_2$.
    If $\boundary_G\hat S>0$, we take $S'=\hat S$ and obtain case~1.
    This includes the boundary of a pre-cluster, since each pre-cluster
    is a union of parts of $\P_2$.

    Otherwise, undo any one of the uncrossings. Let $X=\hat S_A$ be the
    set moved and $C\in\P_1$ its pre-cluster. Since $\boundary_G\hat S=0$,
    the cut edges of $\hat S\triangle X$ are exactly $E(X,V\setminus X)$,
    even if $\hat S$ is a union of connected components.
    As $X$ is a nonempty proper subset of the connected cluster $C$,
    its boundary is positive. Undoing this move gives the same cut as
    performing all the other moves, so
    \[
        0<\boundary_G X=\boundary_G(\hat S\triangle X)\le\frac{\lambda}{1-\delta}.
    \]

    Finally, consider $X$ and its complement in the mirror cluster $C'$.
    Both have cut value $\boundary_G X$. We show that one has volume at most $\nu$.
    By \Cref{lem:bounded-size-cuts} applied to $X\subseteq C$, either
    $\vol_G(X)$ or $\vol_G(C\setminus X)$ is at most $H\boundary_G X/\phi$.
    In the first case take $S'=X$, whose volume in $C'$ equals $\vol_G(X)$.
    In the second case take $S'=C'\setminus X$. This adds the outside
    vertex $z_C$ to $C\setminus X$ when it is present. Its degree equals
    $\boundary_G C$, and we have
    \[
        \boundary_G C=w(X,V\setminus C)+w(C\setminus X,V\setminus C)
        \le\boundary_G X+\vol_G(C\setminus X).
    \]
    Thus in the second case $\vol_{C'}(S')\le 2\vol_G(C\setminus X)+\boundary_G X$.
    In both cases, since $\phi/H\le 1$ and $\delta\le 0.04$,
    \[
        \vol_{C'}(S')\le (2H/\phi+1)\boundary_G X
        \le \frac{3H\lambda}{(1-\delta)\phi}
        \le \frac{4H\lmax}{\phi}\le\nu.
    \]
    This gives case~2.

    In either case, $S'$ represents a proper cut of $G$ of the same value, hence of value at least $\lambda$.
    If $\delta\lambda\le 1/2$, then
    \[
        \frac{\lambda}{1-\delta}-\lambda
        =\frac{\delta\lambda}{1-\delta}\le\frac{1}{2(1-\delta)}<1.
    \]
    By integrality the cut has value $\lambda$. In case~2 it is therefore
    eligible and is a mirror cut of every vertex it contains, since a
    cheaper eligible cut would lift to a cheaper positive cut of $G$.
\end{proof}

\subsection{Cluster Hierarchy}

\begin{definition}[Cluster Hierarchy]\label{def:clusterhierarchy}
    Let $k$ be a positive integer. A $k$-cluster hierarchy consists of
    graphs $G_1,\dots,G_k$ with $G_1=G$ and $\vol(G_k)\le\nu$.
    Each level $j<k$ has a pre-cluster decomposition $\P_1$ of $G_j$,
    a corresponding cluster decomposition
    $\P_2$ and a mirror cluster for each $C\in\P_1$. We obtain $G_{j+1}$
    by contracting each part of $\P_2$ in $G_j$. We use the same
    parameters $(\alpha,\phi,H,\lmax,\lmin,\delta)$ at every level.
\end{definition}

The two cases of \Cref{lem:clusterdecomposition} let us pass a minimum
cut to the next level or find one in a mirror cluster at the current level.

\begin{proposition}\label{prop:clusterhierarchy}
    Let $G_1,\ldots,G_k$ be a $k$-cluster hierarchy of $G$ with minimum
    proper cut value $\lmin\le\lambda\le\lmax$ and $\delta\lambda\le 1/2$.
    There exists either a mirror cut at some level or a cut in the final
    graph $G_k$ that lifts to a minimum proper cut of $G$.
\end{proposition}
\begin{proof}
    Every cut in $G_{j+1}$ lifts to a cut of the same value in $G_j$ by
    expanding the contracted vertices. The same holds for a cut in a
    mirror cluster. Thus no positive cut at any level has value below $\lambda$.

    Starting with $G_1=G$, suppose the minimum proper cut value of $G_j$
    is $\lambda$. If $j<k$, apply \Cref{lem:clusterdecomposition} to a
    minimum proper cut of $G_j$. In case~2 we have a mirror cut of value
    $\lambda$. In case~1 the cut is a union of parts of $\P_2$, so it
    gives a cut of value $\lambda$ in $G_{j+1}$. By the lifting argument
    this cut is again minimum. Continuing in this way, we either find a
    mirror cut or reach $G_k$ with minimum proper cut value $\lambda$.
\end{proof}

%% file: 53-bufferAndCuts.tex
\section{The Mirror Cuts Data Structure}
\label{sec:mirrorcuts}

In this section, we present the Mirror Cuts Data Structure, which maintains the mirror graph and mirror cuts under a sequence of batch edge updates.
A batch update is an update that includes many edge insertions and deletions at once.

It is necessary to consider batch updates, as the data structure is designed to handle the refinement of clusters, that is, replacing a cluster $C$ by $S\subsetneq C$ and $C\setminus S$. 
In the mirror graph this involves deleting the edges between $S$ and $C\setminus S$ and inserting the corresponding edges to the new outside vertices.
Deleting these edges one by one can leave a cut of value $1$ just before the deletion of the last edge. At that point the minimum cut may be too small for LocalKCut to guarantee that it finds every cut we need.

Hence, we introduce batch updates, so all of the edge insertions and deletions can be forwarded to the LocalKCut algorithm \emph{before} any request to it is made.
We use separate identifiers for ordinary and outside vertices, treating unused identifiers as isolated vertices. When a cluster splits, one child may keep its outside vertex. We count each redirected edge copy as a deletion at its old endpoints and an insertion at its new endpoints.

The results in this section rely on the results of \Cref{sec:localkcut} and the data structure we present in \Cref{sec:datastructure}. We adapt the Mirror Cuts Data Structure of \cite[Section~7]{DBLP:conf/soda/El-HayekH026}.
First, we remind the reader about mirror clusters, mirror graphs and mirror cuts:

\mirrorclusters*
\begin{theorem}[Mirror Cuts]\label{thm:mirrorcuts}
    Let $G_{\P_1}=(V,E)$ be the mirror graph of $G$ and partition $\P_1$,
    subject to batches of edge insertions and deletions. The parts of $\P_1$ are connected.
    Let $\lmax,\nu\in\N_+$ with $\lmax\le\nu$, and let $\beta\ge1$ be real.
    Initially and after each batch, every nontrivial mirror cluster $C'$ is connected and
    has minimum cut value at least $\lmax/\beta$.

    On $\mathcal E_{\mathrm{LKC}}$, the data structure maintains a mirror
    cut $S_v$ for each vertex $v$ of $G_{\P_1}$, including each outside
    vertex, whenever one exists. It can return in constant time the minimum
    cut-value over all mirror cuts or the value at a given vertex, together
    with pointers to a minimizing vertex and cut when the value is finite.
    Listing the vertices of a returned cut $S$ takes $O(\card S)$ time.
    
   Let $n$ bound the number of vertices of $G$ and let $n_+$ count the initially nonisolated vertices of $G_{\P_1}$.
   The algorithm runs in $\mirrorp=\tilde O(\LKCp+n_+\nu\LKCq)$ preprocessing time and $\mirroru=\tilde O(\LKCu+\nu\LKCq)$ update time per mirror edge update. It uses $O(n\nu^{2\beta+1})$ words in addition to LocalKCut.
   Preprocessing makes $n_+$ queries and a batch of $K$ mirror edge updates makes at most $2K$ queries, all counted towards $Q$.
   
\end{theorem}

Write $C'_v$ for the mirror containing $v$. This includes when $v$ is an outside vertex.
We run \Cref{thm:localkcut} on $G_{\P_1}$ with parameters $\lmax,\nu,\beta$.
On $\mathcal E_{\mathrm{LKC}}$, a query at $v$ returns every connected
$S\subsetneq C'_v$ containing $v$ with $\vol(S)\le\nu$ and
$\boundary_{C'_v}S\le\lmax$. Indeed, each such cut is within a factor
$\beta$ of the minimum cut in $C'_v$ due to the assumption on the minimum cut value. 
If $S_v$ is a mirror cut of $v$,
then the side $S_v$ of the cut is connected. Otherwise its component
containing $v$ would be an eligible side of a cut of strictly smaller
value. For $\beta<2$, every eligible
side is connected since two components would contribute more than
$\lmax$ in total.
Moreover, each vertex of a nontrivial mirror has degree at least $1$, so each eligible cut has at most $\nu$ vertices.

When an edge is deleted, what can happen is that this edge used to contribute to a cut that was too large to be the only mirror cut of a node $v$, and thus was not necessarily the one maintained by the data structure, but it now needs to be one. This cut is easily found by formulating a request on both endpoints of that edge, and then can be stored at any vertex it includes for which it is a mirror cut.

When an edge is inserted, it might contribute to a cut that was a mirror cut, and thus maintained, but is not anymore after the insertion. This can happen even if both endpoints are in the cut, since its volume increases by two while its cut-size stays the same. Conversely, deleting such an edge can make a cut eligible again.

Finally, we deal with set deletions by simply deleting all the edges in the set in a batch update.

\subsection{Data Structure and Algorithm Description}
We store these cuts using the following data structure: 
\begin{itemize}
    \item For each connected eligible cut, we store its cut-size,
    pointers to all the vertices it contains and pointers to the vertices
    for which it is the mirror cut. We keep the record even when the last
    list is empty.
    \item For each vertex of the mirror graph, including each outside vertex,
    we keep a priority queue of all stored cuts containing it, ordered by
    cut-size. When the priority queue is nonempty, we store its minimum
    and a pointer to a cut attaining it.
    \item We also maintain a heap of the vertices with nonempty priority
    queues, ordered by their minimum cut-values. Whenever a priority queue
    minimum changes we update the corresponding pointer, lists and heap entry.
\end{itemize}

\begin{algo}[Deleting a stored cut]\label{alg:deletions}
    To delete $S$, remove its record from the priority queues at all vertices it contains. If $S$ was the mirror cut of $u$, take the new minimum at $u$, setting its value to $+\infty$ and clearing its pointer if the priority queue is empty. Delete all pointers from and to the record and update the heap accordingly.
\end{algo}

\begin{lemma}\label{lem:deletion}
    \Cref{alg:deletions} takes $\tilde O(\nu)$ time.
\end{lemma}
\begin{proof}
    Store the records in a trie on their sorted vertex lists, with a balanced search tree at each node for its children. Delete unused nodes on removal. In each priority queue, use a balanced search tree on the nonempty cut-sizes and a linked list with deletion pointers for each cut-size. The trie, priority queues and heap thus take $\tilde O(1)$ time per vertex of $S$, and $\card S\le\nu$.
\end{proof}
The high-level description of the Mirror Cuts Data Structure is as follows:
During preprocessing we store all connected eligible cuts.
To process an edge insertion, we note that the edge insertion might increase the cut-size of the mirror cuts it is incident to.
For both insertions and deletions we delete every stored cut containing either endpoint, including those whose volume alone may have changed.
To process an edge deletion, we note that the deletion can decrease the cut-size of a cut that was not a mirror cut before the deletion, but becomes one after this deletion. 
We can find all such cuts by running LocalKCut from the endpoints of the deleted edge. We do the same for insertions to recover all cuts that remain eligible.

We next give the details of this algorithm. %
\begin{algo}[Mirror Cuts Data Structure]\label{alg:maintainmirrors}

   \item  Input:\begin{enumerate}
        \item A mirror graph $G_{\P_1}$ of graph $G$, where edges can be inserted and deleted in batches
        \item A maximum cut value $\lmax$
        \item A maximum volume value $\nu$
        \item An approximation ratio $\beta$
    \end{enumerate} 
    
    \item Data Structure: 
    \begin{enumerate}
        \item For every node, we maintain its priority queue, a minimum cut in the priority queue when one exists, and the corresponding value.
        \item For every stored cut, we maintain pointers from and to the vertices it contains in a sorted list.
        \item A LocalKCut data structure for $G_{\P_1}$ with parameters $\lmax, \nu, \beta$
        \item A heap on the vertices with nonempty priority queues, prioritized by the cut-size of the associated cut
    \end{enumerate}

    \item Preprocessing: 
    \begin{enumerate}
        \item \label{cutspre1} Instantiate the LocalKCut data structure and initialize the empty priority queues at nonisolated vertices. Isolated vertices have an implicit empty priority queue and value $\infty$.
        \item \label{cutspre2} Process every nonisolated node, including outside vertices, using \Cref{alg:processing}.
        \item \label{cutspre3} Instantiate the heap from the resulting minima.
    \end{enumerate}

\justaflag

    \item Handling updates:
    \begin{enumerate}
        \item \label{jhkstep1} Mark both endpoints of every inserted or deleted edge. Before changing any records, scan the priority queues of stored cuts at the marked nodes and collect each cut encountered once.
        \item \label{jhkstep2} Delete the collected cuts using \Cref{alg:deletions}.
        \item \label{jhkstep3} Update the LocalKCut data structure for the entire batch. Unmark nodes of degree zero in the resulting graph.
 \item \label{cutsprocess} Call \Cref{alg:processing} for all the nodes marked for processing.

    \end{enumerate}
 
\end{algo}

\begin{algo}[Processing]\label{alg:processing}
    Input: a vertex $v$.
    \begin{enumerate}
        \item Query LocalKCut at $v$ and let $\mathcal S$ be the returned list of cuts.
        \item For every cut $S \in \mathcal S$, perform the following steps.
         \begin{enumerate}[label=(\alph*), noitemsep]
        \item Reuse the record for $S$ if it exists. Otherwise create it.
        \item For a new record, insert it into the priority queues at each $u\in S$ and update their minima. During preprocessing defer building the heap until Step~\ref{cutspre3}.
    \end{enumerate}
    \end{enumerate}
\end{algo}

We first show the correctness of the above algorithm and then analyze its running time.

\subsection{Correctness}

\begin{lemma}\label{lem:mirror-batches}
    On $\mathcal E_{\mathrm{LKC}}$, after preprocessing and after every batch, \Cref{alg:maintainmirrors} stores exactly one record for each connected eligible cut, with the correct cut-size and priority queue memberships.
\end{lemma}
\begin{proof}
    We prove this by induction on the number of batch updates.
    During preprocessing every connected eligible cut is found at every vertex it contains by \Cref{thm:localkcut}. Conversely, every cut returned is connected and eligible. \Cref{alg:processing} stores repeated cuts only once.

    Suppose the claim holds before a batch. Let $B$ be the set of endpoints marked in Step~\ref{jhkstep1}.
    For $S$ disjoint from $B$, all edges incident to $S$ are unchanged. Thus its connectivity, volume and cut-size are unchanged. If $S$ is connected and has positive cut-size, it is a proper subset of a single mirror both before and after the batch, even if the mirror splits.
    Thus its record and queue memberships remain correct.

    Step~\ref{jhkstep2} deletes precisely the records meeting $B$.
    Every connected eligible cut $S$ meeting $B$ after the batch contains a vertex $v\in B$ of positive degree. Processing $v$ in Step~\ref{cutsprocess} finds $S$ by \Cref{thm:localkcut}.
    Conversely, every cut returned in this step meets $B$ and is connected and eligible in the final graph. This proves the claim.
\end{proof}

Since a minimum eligible cut containing a given vertex is connected, the priority queue minima give the required answers. If a vertex loses its mirror cut, its priority queue gives the new minimum, even if the value increases to $+\infty$ and the vertex itself was not processed. The heap and stored pointers give constant-time access, and listing $S$ takes $O(\card S)$ time.

\subsection{Running time analysis}
\begin{lemma}\label{alg:vertexprocessing}
    Processing a vertex with \Cref{alg:processing} takes $\tilde O(\LKCq\nu)$ time.
\end{lemma}

\begin{proof}
    By \Cref{thm:localkcut}, the query takes $\LKCq$ time and returns
    at most $\nu R=O(\LKCq)$ entries, counting repetitions.
    Each entry contains at most $\nu$ vertices. By the same argument as in \Cref{lem:deletion}, we can list and sort them, look up the record and, if necessary, create it and link it to its vertices in $\tilde O(\nu)$ time.
    The total cost is therefore $\tilde O(\LKCq\nu)$.
\end{proof}

\begin{corollary}
    Preprocessing of the Mirror Cuts Data Structure (\Cref{alg:maintainmirrors}) on $G_{\P_1}$ takes $\tilde O(\LKCp+n_+\nu\LKCq)$ time.
\end{corollary}

\begin{proof}
    By~\Cref{thm:localkcut}, Step~\ref{cutspre1} takes $\tilde O(\LKCp)$ time, including one scan of the mirror edges to identify the nonisolated vertices. By~\Cref{alg:vertexprocessing}, Step~\ref{cutspre2} takes $\tilde O(n_+\nu\LKCq)$ time. Step~\ref{cutspre3} takes $\tilde O(n_+)$ time.
\end{proof}

\begin{corollary}
    Handling an edge insertion or deletion in Steps~\ref{jhkstep1}, \ref{jhkstep2} and~\ref{cutsprocess} in the Mirror Cuts Data Structure (\Cref{alg:maintainmirrors}) takes $\tilde O(\LKCq\nu)$ time per edge in the batch.
\end{corollary}

\begin{proof}
Let $e = (u,v)$ be an inserted or deleted edge.
Consider a stored cut $S$ containing node $u$.
In the graph before the update, every such side of a cut is a target at $u$.
By \Cref{thm:localkcut}, there are at most $\nu^{2\beta+1}=O(\LKCq)$
distinct targets at $u$. The same bound holds at $v$.
Here we use $\nu^{2\beta+1}\le\nu R$ and the query budget of \Cref{thm:localkcut}.
Hence, scanning the queues at $u$ and $v$ in Step~\ref{jhkstep1} and deleting the collected cuts in Step~\ref{jhkstep2} take $\tilde O(\LKCq\nu)$ time by \Cref{lem:deletion}. We mark collected records to avoid repeated deletions.

Processing at most two endpoints per edge in Step~\ref{cutsprocess} takes $\tilde O(\LKCq\nu)$ time by \Cref{alg:vertexprocessing}, hence the result follows.
\end{proof}

\begin{lemma}
    Handling a batch of updates with $K$ edge updates takes $\tilde O(K(\LKCu+\LKCq\nu))$ time.
\end{lemma}

\begin{proof}
    Step~\ref{jhkstep3} takes $\tilde O(\LKCu)$ time per edge by \Cref{thm:localkcut}. The preceding corollary bounds the remaining steps. At most $2K$ distinct endpoints are processed.
\end{proof}

\begin{proof}[Proof of \Cref{thm:mirrorcuts}]
    By \Cref{lem:mirror-batches}, each queue contains exactly the connected
    eligible cuts at its vertex. The minimum over all queues is the minimum
    over all eligible cuts, since each nonempty cut contains a vertex and
    a minimum eligible cut at that vertex is connected. The preceding bounds
    give the claimed running times. Preprocessing makes $n_+$ queries, and
    each batch marks at most two endpoints per edge update.
    
    Finally, each vertex belongs to at most $\nu^{2\beta+1}$ stored cuts by \Cref{thm:localkcut}. As there are at most $2n$ mirror vertices and each record for $S$ uses $O(\card S)$ words including its links and trie nodes, the additional space is $O(n\nu^{2\beta+1})$.
\end{proof}

%% file: 57-static.tex
\newcommand{\AAA}[0]{\textsc{ExactMinCut} }
\newcommand{\UP}[0]{\textsc{UpdatePartition} }

\section{Static  Minimum Proper Cut Algorithm for a Restricted Minimum Cut Range}\label{sec:static}

We maintain the mirror and contracted graphs using \Cref{thm:datastructure}.
Before diving into the dynamic algorithm, we present a simple static algorithm that we will dynamize in later sections.
The algorithm is built on the recursive contraction framework of \cite{DBLP:conf/soda/El-HayekH025} and the pre-cluster decomposition and fragmentation of \cite{DBLP:conf/soda/El-HayekH026}.

\begin{theorem}\label{thm:static}
    Assume we are given as an input:
    \begin{enumerate}
        \item An unweighted undirected graph $G$ with possibly parallel edges.
        \item A positive integer $\lmin$ such that the minimum proper cut $\lambda$ of $G$ is no less than $\lmin$.
        \item An integer $\lmax$ with $\lmin \le \lmax \le 1.2 \lmin $.
    \end{enumerate}
    
    We define:
    \begin{enumerate}
        \item An approximation value $\delta = \min\{0.04, 1/(2\lmax)\}$ %
        \item A real $1\le\beta\le 3$ for intracluster LocalKCut satsifying  
        $\beta\ge 2\lmax/((1-\delta)\lmin)+\eta$ for a fixed
        $0<\eta\le 1/2$, as in \Cref{sec:smallinternal}.
        \item An expansion parameter $\phi\le \delta^4 \cdot n^{-3/k}$ for some integer $k=o(\log n/\log\log n)$ and a slack $H$ of a $(\alpha,\phi)$-expander decomposition of \Cref{sec:expander} for some $\alpha>\phi$ and $\alpha = \Theta(1/\log^3n)$. %
        \item A volume bound $\nu = \lceil4\lmax H/\phi\rceil$.
    \end{enumerate}
    There is a randomized algorithm that, whenever $\vol(G) > \nu/4$: %
\begin{enumerate}
    \item \label{item1} Computes a pre-cluster decomposition $\P_1$ of $G$.
    \item \label{item2} Computes a corresponding cluster decomposition $\P_2$ refining $\P_1$.
    \item \label{item3} Create the mirror graph $G_{\P_1}$ and the contracted graph $G/\P_2$.
    \item \label{item7} Recursively apply the algorithm on the contracted graph $G/\P_2$.
\end{enumerate}
If $\vol(G)< \nu/4$, the algorithm computes the minimum proper cut directly.
In either case, the algorithm outputs:
\begin{enumerate}
    \item \label{item4} If $\lambda\le\lmax$, returns the exact minimum proper cut value $\lambda$.
    \item \label{item5} If $\lambda \le \lmax$, maintains pointers to the cut that achieves the minimum proper cut, and can return on request the nodes of the side $S$ of smaller volume in time $\tilde O(\card S)$ or the cut-edges in time $O(\lambda)$.
    \item \label{item6} If the value of the minimum proper cut is strictly larger than $\lmax$, report ``$\lambda > \lmax$''.
\end{enumerate}
The guarantees hold with high probability. The algorithm runs in $\OO(\EXPp+\LKCp+mH\lmax^4\LKCq)$ time.
\end{theorem}

We next describe the static algorithm. We delegate \Cref{alg:decomposingexpanders} in Step~\ref{step:static2} of the algorithm to \Cref{appendixstatic} since the algorithm is essentially unchanged from \cite{DBLP:conf/soda/El-HayekH025}.

\begin{algo}[Static Algorithm]\label{alg:StaticAlgorithm}
The static algorithm works as follows:
\item Input: A graph $G$ and $\lmin, \lmax, \delta,  \beta, \phi, \nu$ as in \Cref{thm:static}. For the first call to the algorithm $\delta, \beta, \phi$, and $\nu$ are defined as in \Cref{thm:static}.

\item \AAA Data Structure:

If $\vol(G) \ge \nu/4$ the data structure maintains the following:
\begin{enumerate}
    \item \label{staticexpansion} An $(\alpha, \phi)$-expander decomposition of \Cref{sec:expander} for some $\alpha>\phi$ and $\alpha = \Theta(1/\log^3n)$ with slack $H$. 
    \item \label {staticpartition} A two partitions $\P_1, \P_2$ of $G$ where $\P_2$ refines $\P_1$ defined by a labelling of the edges as ``intercluster", ``intracluster'' or ``fragmented''.
    \item \label{staticlabels} A labelling of each cluster $C$ as either ``well-connected'', ``poorly-connected'', or ``fragmented''.
    \item A labeling of each node as ``checked'' or ``unchecked''.
    \item \label{staticdatastructure} An instance of \Cref{thm:datastructure} which maintains the mirror graph $G_{\P_1}$ and the contracted graph $G/{\P_2}$.
    \item \label{staticlocakcut} An instance of randomized LocalKCut on $G\setminus E_{\P_1}$, the disjoint union of the graphs $G[C]$ for $C\in\P_1$, with parameters $(\lmax,\nu,\beta)$ as in \Cref{sec:smallinternal}. This graph includes fragmented edges.
    \item \label{staticmirrors} An instance of the Mirror Cuts Data Structure
    (\Cref{alg:maintainmirrors}) on $G_{\P_1}$ with parameters
    $\lmax,\nu,\beta_{\mathrm{mir}}$, where
    $\beta_{\mathrm{mir}}=\lmax/\lmin\le 6/5$.
    \item \label{staticrecursivecontract} A recursive instance of \Cref{alg:StaticAlgorithm} on the contracted graph $G/{\P_2}$ using the same $\lmin$, $\lmax$, and the rest of the parameters.
\end{enumerate}

\item Rules for cluster classifications:
\begin{enumerate}
    \item Initially, every cluster is ``well-connected''. 
    \item Any cluster $C$ that satisfies $\boundary C < 3\lmax$ becomes ``poorly-connected''.
    \item In $\P_2$, any cluster that is created by  the fragmenting algorithm (\Cref{alg:fragmenting}) becomes ``fragmented'' (note that a ``poorly-connected'' cluster that goes through the fragmenting algorithm untouched still becomes ``fragmented''). This overrides other rules.
\end{enumerate}
   
\item Processing:
\begin{enumerate}[label=(\arabic*),noitemsep]
    \item \label{step:static0} If the graph has volume at most $\nu/4$, compute a minimum cut of each nontrivial connected component using \cite{DBLP:conf/soda/HenzingerLRW24}. Return the smallest such cut and its value if it is at most $\lmax$. Otherwise, including when the graph has no edges, report ``$\lambda>\lmax$''. Terminate this recursive call.
    \item \label{step:static1} Compute an $(\alpha, \phi)$-boundary-linked expander decomposition of $G$ with slack $H$ and $\alpha = \Theta(1/\log^3n)$, using the algorithm in~\Cref{thm:expanderdecomposition}.
    \item \label{staticupdatepartition} Initialize both partitions to the expander decomposition. Run \UP to initialize the structures for this level.
    \item \label{step:static2} Run \Cref{alg:decomposingexpanders} on this expander decomposition $\P_1$ that outputs a decomposition such that  every cluster $C$ with $\boundary C \ge 3\lmax$ contains no $(1-\delta)$-boundary-sparse cut $S$ with $\boundary_C(S) \le \lmax$ and $\vol(S) \le \nu/4$. It also maintains the Mirror Cuts Data Structure  for $G_{\P_1}$ instantiated in  Step~\ref{staticupdatepartition} by calling \UP when needed. 
    \item \label{step:staticfragmenting} Run \Cref{alg:refinebefore} on every poorly-connected part of $\P_1$.
    On each returned leaf, run \Cref{alg:fragmenting} with the saved
    single-vertex answers and fresh queries at pairs. Only the splits
    of \Cref{alg:fragmenting} are temporary and receive the label ``fragmented''.
    Update $G/\P_2$ before recursing.
    
     \item \label{step:static4}Call \Cref{alg:StaticAlgorithm} recursively on the contracted graph $G/{\P_2}$. 

    \item \label{step:static6}
    Return the smallest cut value found among the recursive call in Step~\ref{step:static4} and the minimum over the all the mirror cuts returned by the Mirror Cuts Data Structure (\Cref{alg:maintainmirrors}), if this value is at most $\lmax$.
    Store the pointer  to the cut that achieved this value (if the algorithm is required to return cuts).
    
       If either no cut is found or the smallest found cut is strictly larger than $\lmax$, then report ``$\lambda > \lmax$''. 
\end{enumerate}
\item \textsc{UpdatePartition:}
\begin{enumerate}
    \item Apply the pending edge and partition changes. Take connected components within each part as in \Cref{thm:datastructure}. Label edges between parts of $\P_1$ as ``intercluster'', edges crossing only $\P_2$ as ``fragmented'', and all others as ``intracluster''. Update the cluster classifications and mark both endpoints of every new intercluster edge as unchecked.
    \item Initialize or update Items~\ref{staticdatastructure}, \ref{staticlocakcut} and~\ref{staticmirrors} in batches. Finish all changes to a graph before querying it. Return to the caller, deferring the recursive call on $G/\P_2$ until both partitions are final.
\end{enumerate}

\end{algo}

When Find and Cut splits $C$ along $S$, each component of $G[C\setminus S]$
has an edge to $S$ since $G[C]$ is connected. Since $G[S]$ is also connected,
the split creates at most $1+w(S,C\setminus S)\le 1+\lmax$ parts.
Marking both endpoints of every newly cut edge reaches every part.

A scan of $S$ finds these edges in $O(\vol_G(S))$ time. Within the
partition data structure of \Cref{thm:datastructure}, delete them one
at a time and then reinsert them as intercluster edges. The input graph
remains unchanged throughout this operation. Each deletion
splits at most one part in two in each partition, and reinsertion merges
none. Treat the whole batch as one split in \textsc{UpdatePartition}.
Classify only the final parts and forward only the net changes.
The $2w(S,C\setminus S)$ operations count towards $U$ in \Cref{thm:datastructure}.
They sum to $O((M+R)/\delta)$ between rebuilds by \Cref{lem:boundaries}.
As in \Cref{cor:recourse}, a largest final part by cardinality keeps the
parent's identifier, and moves of old boundary edges are charged separately.

The only use of \Cref{thm:mirrorcuts} is on genuine mirror clusters with parameter $\beta_{\mathrm{mir}} =\lmax/\lmin$.
For connected $C$, omit the isolated outside vertex if $\boundary_G C=0$.
Every cut of the resulting nontrivial mirror lifts to a positive cut of
$G$ of the same value, hence has value at least
$\lmin\ge\lmax/\beta_{\mathrm{mir}}$.
\Cref{thm:mirrorcuts} gives $\mirroru=\tilde O(\LKCu+\nu\LKCq)$ per mirror edge update.
On $G\setminus E_{\P_1}$, Find and Cut uses \eqref{eq:lkc-subsets}
with parameter $\beta$ via \Cref{claim:bsc-bounded}.
Only parts sent to fragmentation need the test of \Cref{lem:smallinternal}.
Both LocalKCut instances use the global $Q$ and $\varepsilon$ of
\Cref{thm:localkcut}, with the trial count determined by their respective
values of $\nu$ and $\beta$.
In bounds involving both instances, $\LKCq$ denotes the larger query time.
By \Cref{lem:smallinternal,lem:refinecost}, each leaf of
\Cref{alg:refinebefore} meets the hypotheses of \Cref{thm:fragmenting}.
Each query at a pair counts once towards $Q$.

The correctness of this algorithm is very similar to the work of El-Hayek, Henzinger and Li~\cite{DBLP:conf/soda/El-HayekH025,DBLP:conf/soda/El-HayekH026}. For the sake of completeness, it is shown in \Cref{appendixstatic}. We next analyze the running time.

\subsection{Running Time Analysis}
Now we are ready to analyze the running time of the static algorithm.
\begin{definition}
    Let $u$ be a vertex. 
    We say that $u$ is \emph{responsible} for a cluster $S$ if, in \Cref{alg:subroutine}, $S$ was cut from its parent cluster after being found by LocalKCut requested on vertex $u$.
\end{definition}

\begin{lemma}\label{lem:nottoomanykargers}
    Let $u$ be a vertex. Vertex $u$ is responsible for at most $O(\nu /\lmin)$ many clusters in $F$.
\end{lemma} 
\begin{proof}
The first cut for which $u$ is responsible reduces the volume of the cluster containing $u$ to at most $\nu$.
    For every subsequent cut for which $u$ is responsible, whenever we split $C$ into $S$ and $C\setminus S$ with $u\in S$, we have
    \[
        \vol_G(C)-\vol_G(S) = \vol_G(C\setminus S) \ge \boundary_G(C\setminus S) \ge \lmin,
    \]
    where the last inequality follows since $C$ is connected and hence $\boundary_G(C\setminus S)>0$.

    Since the partition only undergoes refinements, each subsequent such cut reduces the volume of the cluster containing $u$ by at least $\lmin$. Thus, $u$ is responsible for at most $1+\nu/\lmin=O(\nu/\lmin)$ clusters.
\end{proof}

This lemma is important, as after checking a node, it is not guaranteed to become unchecked. This is because if a boundary-sparse cut is found, a cut is made, but the node stays unchecked. 
Hence this bounds how many times a vertex is being checked, that is, how many times we need to run LocalKCut on any individual vertex. It follows that we can bound the total number of call to LocalKCut.

\begin{lemma}\label{lem:nooflocalkcuts}
    The total number of calls to LocalKCut in \Cref{alg:decomposingexpanders} is $\Tilde O\PAR{\frac {M\nu}{\delta} }$, where $M=O(m \phi)$ is the number of inter-expander edges.
\end{lemma}

\begin{proof}
Initially, only endpoints of inter-expander edges are marked as unchecked.
Subsequently, a vertex becomes unchecked only at an endpoint of a newly
created intercluster edge.
By \Cref{lem:boundaries} with $R=0$, the cumulative number of edges made intercluster in $\P_1$,
including the initial edges, is $O(M/\delta)$.
Thus, counting repetitions, vertices are marked as unchecked at most $O(M/\delta)$ times.
    
By \Cref{lem:nottoomanykargers}, at most $O(\nu/\lmin) = O(\nu)$
such executions of \Cref{step:fcl1} at vertex $u$ result in a split. Every other execution marks $u$ as checked.
Thus, the total number of calls to LocalKCut is as the lemma claims.
\end{proof}

The level of a call is the number of contractions in Item~\ref{staticrecursivecontract} on the path from the initial graph. The two recursive visits in \Cref{alg:refinebefore} are local to the current level.

\begin{lemma}\label{lem:norecursivecallse}
The number of recursion levels of \Cref{alg:StaticAlgorithm} is at most $k$.
\end{lemma}

\begin{proof}
Let $m_i$ denote the number of edges in the input graph of
the $i$-th recursive call, where $m_0=m$.
Step~\ref{step:static1} of the algorithm creates
$M=\tilde O(m_i\phi)$ inter-expander edges.
By \Cref{lem:inter-clusteredges}, the number of
inter-cluster edges, which form the input graph of
the $(i+1)$-th recursive call, satisfies
\[
    m_{i+1}
    \leq \tilde O\left(m_i\phi\cdot\frac{1}{\delta^3}\right)
    = \tilde O\left(\frac{m_i\delta}{n^{3/k}}\right)
    \leq \frac{m_i}{n^{2/k}},
\]
where the equality follows from 
$\phi=\delta^4 n^{-3/k}$, and the last inequality
follows since $\delta\leq 1$ and
$k=o(\log n/\log\log n)$ implies that
$c\delta \log^{O(1)}n\leq n^{1/k}$ for any constant $c$ and sufficiently large $n$.
The number of edges at the $i$-th level of the cluster decomposition is at most $m_i\leq \frac{m}{n^{2i/k}}$.
Since $m\le n^2$, the recursion finishes after at most $k$ levels.
\end{proof}

\begin{theorem} \label{thm:staticruntime}
    The total running time of \Cref{alg:StaticAlgorithm} is $\Statict=\OO\left( \EXPp+\LKCp+ m H\lmax^4\LKCq \right)$.
\end{theorem}

\begin{proof}
    Let us first analyse one level of the recursion. 
    \begin{itemize}
        \item  Step~\ref{step:static0} takes $\OO(m)$ time using e.g. \cite{DBLP:conf/soda/HenzingerLRW24}.
        \item  Step~\ref{step:static1} takes \EXPp as proven in~\Cref{thm:expanderdecomposition}. It creates $M=\OO(m \phi)$ inter-expander edges. 
        \item Step~\ref{staticupdatepartition} initialises the LocalKCut and Mirror Cuts data structures and takes $\OO(\LKCp+\mirrorp)$ time by \Cref{thm:localkcut,thm:mirrorcuts}.
    \item Step~\ref{step:static2} 
     queries LocalKCut a total of $\Tilde O\PAR{\frac{M\nu}{\delta}}$ times by \Cref{lem:nooflocalkcuts}, each query taking $\LKCq$ time. Each query leads to at most one split in Find and Cut. Scanning the chosen set $S$ fits within the query bound since $\vol_G(S)\leq\nu\le O(\LKCq)$. The total running time of this step is  $\Tilde O\PAR{\frac{M\nu\LKCq}{\delta}}$.%

    By \Cref{lem:boundaries} with $R=0$, these splits create $O(M/\delta)$ intercluster edges in total. As in \Cref{cor:recourse}, assigning the parent's identifier to a largest child by cardinality gives $\OO(M/\delta)$ mirror edge updates in total. This takes $\OO((M/\delta)(\LKCu+\mirroru+\nu))$ time.

        \item Step~\ref{step:staticfragmenting} refines each poorly-connected cluster of $\P_1$ and fragments the resulting leaves in $\P_2$. By \Cref{lem:boundaries} with $R=0$, at the start of this step we have $\sum_{C\in\P_1}\boundary_G C=O(M/\delta)$. Since every cluster of positive boundary satisfies $\boundary_G C\geq\lmin$ and $\lmax\leq 1.2\lmin$, there are at most $O(M/(\delta\lmax))$ such clusters. %

        By \Cref{lem:refinecost}, refining each initial cluster
        using \Cref{alg:refinebefore} takes
        $\tilde O(\lmax\nu\LKCq)$ time, including all recursive
        calls, and produces $O(1)$ leaves.
        By \Cref{lem:smallinternal,lem:refinecost}, each leaf
        satisfies the hypotheses of \Cref{thm:fragmenting}
        and can therefore be fragmented in
        $\tilde O(\delta^{-2}\lmax\nu\LKCq)$ time.
    
        Each split removes $O(\lmax)$ edges from the intracluster LocalKCut instance and changes
        $O(\lmax)$ mirror edges, including those already
        leaving the parent cluster, since $\boundary_G C\leq 6\lmax$.
        By \Cref{lem:refinecost}, each initial cluster undergoes
        $O(1)$ permanent splits. Hence, by \Cref{thm:localkcut,thm:mirrorcuts}, maintaining both data structures takes $\tilde O\left(\frac{M}{\delta}(\LKCu+\mirroru)\right)$ time.
    
        By \Cref{thm:fragmenting}, each leaf is fragmented into $\tilde O(\delta^{-2})$ clusters, each of boundary at most $6\lmax$. Thus, the total number of edge updates to the
        partition data structure of \Cref{sec:datastructure} during this step is
       $ \tilde O\left( \frac{M}{\delta\lmax}\cdot \frac{\lmax}{\delta^2} \right) =\tilde O\left(\frac{M}{\delta^3}\right). $
        By \Cref{thm:datastructure}, these updates contribute $\tilde O(M\nu/\delta^3)$ to the running time.
        The total running time of this step is
        \begin{align*}
            \tilde O\left( \frac{M}{\delta\lmax}\cdot \frac{\lmax\nu\LKCq}{\delta^2} +\frac{M}{\delta}(\LKCu+\mirroru) +\frac{M\nu}{\delta^3} \right)
            =\tilde O\left(\frac{M(\LKCu+\mirroru)}{\delta} + \frac{M\nu\LKCq}{\delta^3} \right).
        \end{align*}
        \item  Step~\ref{step:static4} makes a single recursive call on the contracted graph $G/\P_2$, which is already maintained by \Cref{thm:datastructure}.
        \item Step~\ref{step:static6} takes $O(1)$ time by \Cref{thm:mirrorcuts}.

    \end{itemize}
Let $m_i$ denote the number of input edges at level $i$, where $m_0=m$. By \Cref{lem:norecursivecallse},
$ \sum_{i\geq 0}m_i \leq m\sum_{i\geq 0}\frac{1}{n^{2i/k}} =O(m)$.
Since all parameters remain unchanged throughout the
recursion, the number of inter-expander edges across
all levels is $\OO(m\phi)$. The preprocessing bounds of \Cref{thm:expanderdecomposition,thm:localkcut} are linear in the number of edges up to polylogarithmic factors.

Note that since the Mirror Cuts data structure uses a smaller $\beta_\mathrm{mir}\le 6/5$, it can be shown that the terms with $\mirrorp$ and $\mirroru$ can be absorbed.
Consequently, summing over all recursion levels and using $M=\OO(m \phi)$, $\nu = \lceil4\lmax H/\phi\rceil$, and $\delta= \min\{0.04, 1/(2\lmax)\}$ gives the final running time as follows:
\[
    {\Statict} 
    = \OO\left( \EXPp+\LKCp+ m H\lmax^4\LKCq \right). \qedhere
\]
   
\end{proof}

%% file: 58-dynamic.tex
\section{The Dynamic Algorithm}\label{sec:dynamic}
The dynamic algorithm starts by running the static algorithm, which sets up
a pre-cluster decomposition $\P_1$ and a corresponding cluster decomposition
$\P_2$ at each level. Between consecutive complete rebuilds, all LocalKCut
instances at all levels use the same $Q$ and $\varepsilon$
from \Cref{thm:localkcut}. The event
$\mathcal E_{\mathrm{LKC}}$ covers preprocessing, Find and Cut, refinement,
fragmentation (including queries at pairs) and mirror queries at every level 
during this interval.

We then maintain this data structure on each layer, by realizing that each intracluster edge insertion and intercluster edge deletion cannot create any $(1-\delta)$-boundary-sparse cut, while for any other update, only a limited number of calls to LocalKCut suffice to find all newly created $(1-\delta)$-boundary-sparse cuts.

In fact, we will simply mark a few nodes after each update as unchecked, so as to make sure that \Cref{inv:cuttingisgood} holds, and then run the corresponding part of the algorithm again.
The goal is to have after each update a cluster decomposition as in \Cref{lem:clusterdecomposition}.

We use \Cref{thm:datastructure} to update both partitions and their associated graphs.
We undo each temporary fragmentation before applying changes to the
part or its incident edges, using the merge order of \Cref{lem:undo-fragmenting}.

We describe below the main structure of the dynamic algorithm:

\begin{algo}\label{alg:dynamicestimate} 

Data Structure: The data structure is the same as in the static algorithm (\Cref{alg:StaticAlgorithm}). 

Preprocessing:
\begin{enumerate}[noitemsep]
    \item Run \Cref{alg:StaticAlgorithm}
\end{enumerate}

Processing updates:

\begin{enumerate}[noitemsep]
  \item If the graph has volume at most $\nu/4$, run a connectivity algorithm then a static algorithm (\cite{DBLP:conf/soda/HenzingerLRW24}) on all connected components, and return the minimum cut found. If the graph has no edges, output ``$\lambda > \lmax$''. In any case, stop this call to the algorithm.
    \item  Run \Cref{alg:dynclusterdecompose}.
    \Cref{alg:dynclusterdecompose} is the dynamic algorithm that maintains the pre-cluster decomposition and the cluster decomposition.
    \item  Maintain the contracted graph where each cluster output by \Cref{alg:dynclusterdecompose} is contracted into a node, and call recursively \Cref{alg:dynamicestimate} on that contracted graph (as described in \Cref{sec:datastructure})
    \item Output the value of the minimum \proper cut found among the cut returned by the recursive call and the mirror clusters, if that value falls in $[\lmin, \lmax]$.  Store pointers to the corresponding cut. If the smallest cut found is larger than $\lmax$ (or no cut is found), report ``$\lambda > \lmax$''.
\end{enumerate}

\end{algo}
Since the cluster decomposition satisfies the conditions of \Cref{lem:clusterdecomposition} at every point, this proves correctness.

The subsections below will prove the following lemma:

\begin{restatable}{lemma}{lemrecourse}\label{lem:clusterdec}
In \Cref{alg:dynclusterdecompose}:
\begin{enumerate}[noitemsep]
    \item  The amortized recourse%
    \footnote{the recourse is the number of modifications to the edges of the contracted graph}
    per updated edge is $\Tilde O\PAR{\frac {\EXPr} {\delta^3} \lmax}$
    \item At every time step, and every level, if $\tilde m$ is the number of edges input on that level, the number of intercluster edges in $\P_2$ is at most $\Tilde{O} \PAR{ \frac {\tilde m\phi} {\delta^3}} $, and thus the recursive call will have as input at most $\Tilde{O} \PAR{ \frac {\tilde m\phi} {\delta^3}} $ edges.
    \item The amortized update time is $\tilde O\PAR{\EXPu+\frac{\EXPr}{\delta^3} ( \LKCu + \lmax \nu \LKCq)}$ on each level -- excluding recursive calls.
\end{enumerate}
\end{restatable}

As in the static algorithm, the recursion depth increases when recursing on the contracted graph $G/\P_2$. 
The runtime of \Cref{alg:refinebefore} are accounted for on the current level and are included in \Cref{lem:clusterdec}.

\begin{lemma}\label{lem:norecursivecalls2e}
The number of recursion levels of \Cref{alg:dynamicestimate} is at most $k$.
\end{lemma}

\begin{proof}
Fix an arbitrary time, and let $m_i$ denote the number of edges in the input graph of the $i$-th recursive instance, where $m_0=m$. By \Cref{lem:clusterdec}  and our choice of $\phi=\delta^4 n^{-3/k}$ for $k=o(\log n/\log\log n)$,
we have
\[
    m_{i+1}
    \leq \tilde O\left(\frac{m_i\phi}{\delta^3}\right)
    = \tilde O\left(\frac{m_i\delta}{n^{3/k}}\right)
    \leq \frac{m_i}{n^{2/k}}.
\]
This is the same argument as in \Cref{lem:norecursivecallse}, so the number of edges in the $i$-th level of the cluster decomposition is $m_i \le \frac{m}{n^{2i/k}}$. We conclude the recursion depth is at most $k$.
\end{proof}

\begin{lemma} \label{lem:dynamicrunningtime}
    The amortized update time of \Cref{alg:dynamicestimate} over all recursion levels is
 \[       \left(\OO(1)\cdot\EXPr\lmax^4\right)^{k-1}
        \left( \frac{\EXPr}{m\phi}(\EXPp+\LKCp)
            +\EXPu
            +\EXPr\lmax^3
            \left( \LKCu+\frac{H\lmax^2}{\phi}\LKCq \right) \right).\]
\end{lemma}

\begin{proof}
 By \Cref{lem:clusterdec}, the amortized recourse at each level is $\OO(\EXPr\lmax/\delta^3)$, including the changes to the contracted graph caused by rebuilds. Summing geometrically over the at most $k$ levels guaranteed by \Cref{lem:norecursivecalls2e}, we obtain
    $\left( {\OO(1)\cdot\EXPr\lmax}/{\delta^3} \right)^{k-1}$
    amortized edge updates across all levels per input update.
    Multiplying by the single-level amortized update time
    of \Cref{lem:clusterdec}, including the cost of rebuilding the static data structure every $O(\EXPr/(m\phi))$ updates with runtime proved in \Cref{thm:staticruntime} gives the desired bound (the large preprocessing term is subsumed as $\nu = \lceil4\lmax H/\phi\rceil$).
\end{proof}

\begin{lemma}
    Suppose that $\lambda\ge \lmin$ initially and after every update. Then, w.h.p \Cref{alg:dynamicestimate} maintains a minimum proper cut and its value whenever the value is at most $\lmax$, and otherwise reports ``$\lambda>\lmax$''.
\end{lemma}

\begin{proof}
    Condition on $\mathcal E_{\mathrm{LKC}}$ and the
    success of all expander decompositions. By \Cref{prop:clusterhierarchy}, since we choose $\delta \le 1/(2\lmax)$, the algorithm is exact when the minimum proper cut satisfies  $\lambda \le \lmax$. 
\end{proof}

This allows us to conclude our main theorem.

\maintheorem*
\begin{proof}
We maintain an instance of the data structure of \Cref{alg:dynamicestimate} with $\lmin=1.2^i$ and  $\lmax=1.2^{i+1}$ for each $i=1,\dots, \ceil{\log_{1.2}n}$.
Update the data structures in increasing order of their ranges, stopping as soon as an instance returns a minimum cut and deferring updates to all remaining data structures.
If we conclude current minimum cut value satisfies $\lambda>n$, recompute the minimum cut after each update with any static polynomial time algorithm with edges represented by multiplicities.

We additionally maintain the connected components of $G$ using~\cite{holm2001poly}. Whenever $G$ is disconnected, we return a cut of value zero by taking any connected component and defer all updates to the data structures.

Whenever we use a copy of a data structure, we already know that the current minimum cut is at least its respective $\lmin$. 
We initialize each data structure upon its first use and subsequently bring it up to date by applying all pending insertions before all pending deletions. Since both the previous and the current graph are connected and every intermediate graph contains either the previous or the current graph as a subgraph, this preserves the lower bound $\lmin$ throughout.
Correctness follows immediately from the correctness of \Cref{alg:dynamicestimate}.

Since we start from an empty graph, the number of edges when an instance of the data structure is first initialized is at most the number of preceding insertions which we can amortize.

Set $\beta=3$, $\delta=\min\{0.04,1/(2\lmax)\}$, and $\phi = \delta^4n^{-3/k}$.
Since $1.2\lmin=\lmax$, these parameters satisfy the requirements
of \Cref{sec:smallinternal} (we could have chosen $\beta = 2+\eta$ for an arbitrarily small constant $\eta>0$ provided we adjust some of the other constants; this only improves constants in the exponent). By \Cref{thm:localkcut,thm:expanderdecomposition}, we have
\begin{gather*}
        \EXPp=\OO(m/\phi),\quad
        \EXPu=2^{O(\sqrt{\log n})}/{\phi^2},
        \quad
        \EXPr=2^{O(\sqrt{\log n})},\quad H=2^{O(\sqrt{\log n})},\\
        \nu=2^{O(\sqrt{\log n})}n^{3/k}\lmax^5, \quad
        \LKCp=\OO(m+1),\quad
        \LKCu=\OO(1),\quad
        \LKCq=\OO(\nu^{2\beta+1}).
\end{gather*}

Substituting these bounds into \Cref{lem:dynamicrunningtime},
the amortized update time of a single instance of the data structure is
\begin{align*}
    &\left(2^{O(\sqrt{\log n})}\lmax^4\right)^{k-1}
    \cdot 2^{O(\sqrt{\log n})}n^{O(1/k)}\lmax^{O(1)} =
    2^{O(k\sqrt{\log n})}n^{O(1/k)}\lmax^{O(k)}.
\end{align*}
choosing
\[
    k=\ceil{\sqrt{\log n/\left( {\sqrt{\log n}+\log\lmax}\right)}}
\]
gives an amortized update time of $2^{O\left( \log^{3/4}n+\sqrt{\log n\log\lmax} \right)}$.
This is increasing in $\lmax$, so the update time is dominated by that the data structure whose interval $[\lmin, \lmax]$ contains the true min cut value. Each data structure processes each update at most once, and there are at most $O(\log n)$ data structures, so the amortized update time is $n^{o(1)}$ if the min cut value $\lambda=n^{o(1)}$ and $n^{O(\sqrt{\varepsilon})}$ if $\lambda = n^{\varepsilon}$.
The high-probability guarantee follows by taking a union bound over all data structures. The data structure stores the value of the minimum cut and can report it in $O(1)$ time, and maintains pointers to the corresponding cut which can be reported in $O(\lambda)$ time.
\end{proof}

\subsection{Proof of \Cref{lem:clusterdec}}
In this subsection, we are given a graph with updates, and our goal is to maintain a cluster decomposition of this graph such that no cluster contains a cut of cut-size at most $\lmax$ that is $(1-\delta)$-boundary sparse.
As in the static setting the main idea is to maintain a dynamic expander decomposition which we refine further. 

\begin{definition}
    We say that an edge $e=(u,v)$ is \emph{incident} to a cluster $C$ if either $u$ or $v$ (or both) are in $C$.
\end{definition}

\begin{algo}[Maintaining the cluster decomposition]\label{alg:dynclusterdecompose}
    Preprocessing: We run the static algorithm on the initial graph, with the preprocessing of \Cref{thm:expanderdecomposition} for the expander decomposition.

    Handling updates: 
    During a rebuild interval, process each update together with all changes
    it induces in the expander decomposition. Use the same order for each
    incoming batch from the preceding recursion level.
    \begin{enumerate}[noitemsep]
        \item Before changing an affected part of $\P_1$, undo its temporary
        fragmentation in $\P_2$. Keep all permanent splits and call \textsc{UpdatePartition}.
        Apply the batch and refine $\P_1$ to respect the current expanders,
        taking connected components within each part. Run \textsc{UpdatePartition}
        and mark endpoints of updated edges as unchecked.
        \item A part is affected if its vertices, internal edges, incident
        boundary edges or classification changed. Include newly created parts.
        For each affected well-connected part mark the inside endpoints of
        $2\lmax$ boundary edges with checked inside endpoints as unchecked,
        taking all such edges if fewer are available.
        \item Run Find and Cut (\Cref{alg:subroutine}) while a well-connected
        part of $\P_1$ contains an unchecked vertex.
        \item Run \Cref{alg:refinebefore} once per affected poorly-connected
        part remaining in $\P_1$. Its children inherit the poorly-connected
        label since their boundaries decrease. Process them in this recursion
        only. On each returned leaf, run \Cref{alg:fragmenting} with its
        saved single-vertex answers and fresh queries at pairs.
        Send the net changes of $G/\P_2$ to the next level
        together after finishing the batch.
    \end{enumerate}

    Let $m_0$ be the number of edges in the graph when the data structure was last rebuilt. If the number of cumulative updates exceeds $O(\frac{m_0\phi}{\EXPr})$, we restart from scratch, i.e., we run the preprocessing step on the full graph.
\item Rules for Cluster Classification:
\begin{enumerate}
    \item By default, every cluster is ``well-connected''
    \item Any cluster $C$ that satisfies $\boundary C < 3\lmax$ becomes ``poorly-connected''. Between the two thresholds a cluster retains its label.
    \item Any cluster $C$ that satisfies $\boundary C \ge 6\lmax$ becomes ``well-connected''
    \item In $\P_2$, any cluster that is the result of the fragmenting algorithm becomes ``fragmented'' (note that a ``poorly-connected'' cluster that goes through the fragmenting algorithm untouched still becomes ``fragmented''). This overrides other rules.
\end{enumerate}
\end{algo}

We start by showing the correctness of the algorithm.

\subsubsection{Correctness}

After the batch and the well-connected splits, every part sent to
\Cref{alg:refinebefore} is connected, lies in a current expander, and has
boundary at most $6\lmax$. On $\mathcal E_{\mathrm{LKC}}$,
\Cref{lem:smallinternal} applies to every such visit.
The boundary of each child decreases by \Cref{lem:refinecost}, so a child
stays below the threshold for returning to Find and Cut. An unaffected
poorly-connected part has unchanged internal graph and boundary edges,
so its previous test remains valid. Each new leaf has boundary at most
$6\lmax$ and internal minimum greater than $\lmax/\beta$. Thus
\Cref{thm:fragmenting} applies to it on the same event, completing the
update of $\P_2$.

\subsubsection{Running time}

Recall in \Cref{lem:boundaries} that $M$ counts initial inter-expander edges and $R$ counts input edge updates and edges separated by expander refinements so far, with multiplicity. %
In particular $R$ includes the input updates even when the expander labels do not change.
Over one rebuild interval, the initial inter-expander edges and the updates to the expander decomposition give $M+R=\OO(m\phi)$.

\begin{lemma}
    Over one rebuild interval, Find and Cut makes $O((M+R)/\delta)$ queries to LocalKCut.
\end{lemma}

\begin{proof}
    Initially, at most $2M$ vertices are marked as unchecked.
    By \Cref{lem:boundaries}, newly separated edges in $\P_1$ account for $O((M+R)/\delta)$ additional endpoint markings.
    Each input update and forced separation affects at most two old parts and accounts for $O(\lmax)$ additional markings.
    Thus, the total number of markings is
    $O\left((M+R)/\delta+R\lmax\right)
        =\OO\left((M+R)/\delta \right)$,
    since $\delta\leq 1/(2\lmax)$.

    Each unsuccessful query marks an unchecked vertex as checked, while each successful query permanently separates at least one edge, since the current part is connected. Thus both quantities are bounded by $O((M+R)/\delta)$.
\end{proof}

\begin{lemma}
    During one rebuild interval there are $O((M+R)/\delta)$ visits in \Cref{alg:refinebefore} on parts of positive boundary and at most as many calls of \Cref{alg:fragmenting} on such parts.
\end{lemma}

\begin{proof}
    Charge each initial part of positive boundary to an incident inter-expander edge.
    Each subsequent non-recursive call to \Cref{alg:refinebefore} is on a part incident to an updated or newly separated edge.
    A split into components after a deletion can be charged to the deleted edges.
    Each batch triggers at most one non-recursive call per affected part so each edge update or separation is charged at most twice, once per endpoint of the edge.
    By \Cref{lem:boundaries}, this gives $O((M+R)/\delta)$ non-recursive calls.
    By \Cref{lem:refinecost}, each such call accounts for only $O(1)$ visits, including the leaves, each of which requires at most one call to \Cref{alg:fragmenting}.
\end{proof}

\begin{lemma}
    During one rebuild interval there are $O((M+R)/\delta)$ visits in \Cref{alg:refinebefore} on parts of positive boundary and at most as many calls of \Cref{alg:fragmenting} on such parts.
\end{lemma}

\begin{proof}
    Charge an initial part of positive boundary to an incident inter-expander
    edge. Subsequently a root of a new call is incident to an update or a
    newly separated edge. A split into components after a deletion can be
    charged to the deleted edges. Each edge has two endpoints, and each
    affected part is scheduled once per batch. By \Cref{lem:boundaries}
    this gives $O((M+R)/\delta)$ roots. By \Cref{lem:refinecost}, each root
    accounts for only $O(1)$ visits, including the leaves. Parts of boundary
    zero require no queries and cannot have a boundary-sparse cut.
\end{proof}

Each call to \Cref{alg:fragmenting} adds at most $\binom{6\lmax}{2}$
queries at pairs to the saved answers. The calls on parts of positive
boundary contribute $O((M+R)\lmax^2/\delta)$ queries towards $Q$ and take
$\tilde O((M+R)\Fragt/\delta)$ time over this interval, excluding
partition updates. Here $R$ counts updates and forced separations as
in \Cref{lem:boundaries}.

\begin{corollary}\label{cor:recourse}
    Over one rebuild interval the recourse of \Cref{alg:dynclusterdecompose}
    is $\tilde O((M+R)\lmax/\delta^3)$.
\end{corollary}

\begin{proof}
    By \Cref{lem:boundaries} there are $O((M+R)/\delta)$ newly separated
    edges in $\P_1$, counted cumulatively. A split by \Cref{alg:refinebefore}
    also moves at most $6\lmax$ old boundary edges, for a total of
    $O((M+R)/\delta)$ such moves by the split count in \Cref{lem:boundaries}.

    To count moves under all permanent refinements, let a child with the
    most vertices inherit the parent's identifier. Each vertex changes
    identifiers at most $\log_2 n$ times between rebuilds, since its part
    then at least halves in size. Charge moves of old crossing edges to
    their endpoints over the lifetime of each edge, counting a reinsertion
    as a new edge. This costs $\tilde O((M+R)/\delta)$ in total.

    Count temporary changes separately, keeping the parent identifier
    available when undoing fragmentation. By \Cref{thm:fragmenting}, each call
    creates $\tilde O(\delta^{-2})$ parts of boundary at most $6\lmax$ each.
    Each of the $O((M+R)/\delta)$ calls and its reversal therefore affect
    $\tilde O(\lmax/\delta^2)$ edges, including old incident edges.
    Sending only net changes cannot increase the count.
\end{proof}

\begin{corollary}\label{cor:time}
    Over a rebuild interval, the additional cost of \Cref{alg:refinebefore},
    including updates it causes in LocalKCut and Mirror Cuts, is
    \[
        \tilde O\left(\frac{M+R}{\delta}
        (\lmax\nu\LKCq+\LKCu+\mirroru)\right).
    \]
    Here $\nu=\ceil{4H\lmax/\phi}$. We count the partition data structure
    separately under \Cref{thm:datastructure}.
\end{corollary}

\begin{proof}
    The visit bound and \Cref{lem:refinecost} give the first term.
    The number of permanent splits caused by the test is
    $O((M+R)/(\delta\lmax))$ by \Cref{lem:boundaries}.
    Each deletes at most $\lmax$ edges from the intracluster graph
    and changes $O(\lmax)$ mirror edges, including those leaving the parent.
    Applying the two update bounds gives the other terms.
\end{proof}

We now combine the bounds for one rebuild interval.

\lemrecourse*

\begin{proof}
    Item 1 is immediate from \Cref{cor:recourse} as we can amortize the recourse over all updates between two rebuilds.

    For Item 2, apply \Cref{lem:boundaries} to the current prefix.
    By \Cref{thm:fragmenting}, the sum of the boundaries in $\P_2$ is at
    most $\tilde O(\delta^{-2})$ times the sum in $\P_1$, as in
    \Cref{lem:inter-clusteredges}.
    This gives $\tilde O((M+R)/\delta^3)$ crossing edges in $\P_2$ at the end
    of each batch. Using $M+R=O(\tilde m\phi)$ yields the stated bound.
    
    For Item 3, \Cref{cor:time} accounts for detection and the updates it
    triggers. Add the costs of the rebuild, the expander decomposition,
    Find and Cut, fragmentation and the remaining data structure updates.
    Dividing by the number of updates in the interval gives the amortized cost.
\end{proof}

%% file: 54-datastructure.tex
\section{Data Structure}\label{sec:datastructure}

Let $G$ be the graph at the current level of the hierarchy. To report the
vertices of a cut found in $G/\P_2$ as in \Cref{thm:static}, we need to
determine which side has smaller volume in the original graph. Contracting
a cluster $C\in\P_2$ removes its internal edges, so the degree of the new
vertex counts only the edges leaving $C$.

We therefore label the new vertex with the \emph{inner volume} $\invol(C)$,
the number of edges in the original graph with both endpoints among the
vertices represented by $C$. Each such edge contributes twice to the sum
of their degrees, while each edge leaving $C$ contributes once. Thus the
volume of a side of the cut in the original graph is the sum of
$2\invol(C)+\boundary_G C$ over the clusters on that side.

Each original vertex has label zero. When contracting $C$, we sum the
labels of its vertices to count the edges removed by earlier contractions
within $C$. Adding the $\card{E(G[C])}$ edges removed in this contraction
gives $\invol(C)$.

We use the following data structure from~\cite[Theorem~10.1]{DBLP:conf/soda/El-HayekH026}.

\begin{theorem}\label{thm:datastructure}
    Consider a graph $G$ subject to edge insertions and deletions, with
    vertex labels as above and two dynamic partitions $\P_1$ and $\P_2$.
    In either partition, a split replaces a cluster $C$ by $S$ and
    $C\setminus S$ for some $\varnothing\ne S\subsetneq C$.
    The partition $\P_1$ allows only splits. In $\P_2$, we may also
    merge two clusters $C$ and $D$ if $\min\{\vol_G(C),\vol_G(D)\}\le\nu$,
    where $\nu\in\N_+$.

    Each edge is labeled ``intracluster'', ``fragmented'', or ``intercluster''.
    The connected components formed by the intracluster and fragmented
    edges give $\P_1$. Using only the intracluster edges gives the
    refinement $\P_2$.

    There exists a data structure that maintains the mirror graph $G_{\P_1}$
    and the contracted graph $G/\P_2$. In $G/\P_2$, the vertex obtained
    by contracting $C$ has label $\invol(C)$.
    Preprocessing and $U$ edge updates take $\tilde O(m+U\nu)$ time in total.
    Given $S\subseteq C$ for $C\in\P_2$, the data structure can test in
    $\tilde O(\vol_G(S))$ time whether $S$ is $(1-\delta)$-boundary sparse in $C$.
    It can also store a constant number of parameters for each vertex,
    edge and cluster and access each parameter in constant time.
\end{theorem}

%% file: 90-correctness-static.tex
\section{Correctness of Algorithm \ref{alg:StaticAlgorithm}}

\label{appendixstatic}

Throughout this section, we we condition on
the local cut algorithm not failing, $\mathcal E_{\mathrm{LKC}}$, and the success of all
expander decompositions.
First, let's argue about the base case. 
For a graph with volume at most $\nu/4$, the result holds by correctness of the algorithms we call. This trivially satisfies the requirements of our algorithm.

Let us now argue in the general case.
Note that if $\lambda > \lmax$, the algorithm cannot find a proper cut of value at most $\lmax$ (as such a cut does not exist), and will report that $\lambda > \lmax$.

If $\lambda \le \lmax$, then we need to show that the algorithm finds a minimum proper cut $S'$ in $G$ with either the calls to the Mirror Cuts Data Structure (\Cref{alg:maintainmirrors}) in Step~\ref{staticmirrors} or the recursive call of Step~\ref{step:static4}. For this we rely on the following lemma.

\begin{lemma}
    In \Cref{alg:StaticAlgorithm}, the contracted graph of~\Cref{step:static4} and the mirror clusters of \Cref{staticmirrors} preserve the cut values of the corresponding non-contracted cuts of $G$ and given a cut in one of them, one can reconstruct the corresponding cut in $G$.
\end{lemma}

\begin{proof}
    This is immediate as they are contractions of the original graph, and thus preserve cuts.
\end{proof}

By \Cref{cor:3.15}, the partition after Step~\ref{step:static2} is a pre-cluster decomposition.
\Cref{lem:updateissparse} shows that the permanent splits in Step~\ref{step:staticfragmenting} preserve this property.
On $\mathcal E_{\mathrm{LKC}}$, \Cref{lem:smallinternal,lem:refinecost}
give the required internal minimum and boundary bound for each leaf.
By \Cref{thm:fragmenting} the resulting connected parts satisfy both
fragmentation properties, giving the corresponding cluster decomposition $\P_2$.
As we show in Section~\ref{sec:mirrorcuts}, \Cref{alg:maintainmirrors} in Item~\ref{staticmirrors} of our data structure finds, on $\mathcal E_{\mathrm{LKC}}$, the minimum over all the mirror cuts
in the mirror graph $G_{\P_1}$ at this level of the cluster hierarchy. 
Indeed, for any local cut $S$ of positive value at most $\lmax$ in a mirror $C'$, we can take any $v\in S$, possibly the outside vertex $z_C$. By \Cref{thm:mirrorcuts}, the minimum at $v$ in $C'$ is at most $\boundary_{C'} S$.

Step~\ref{step:static4} of the \AAA algorithm calls itself recursively, which ensures the full cluster hierarchy is built down to the base case. Since $\delta\leq 1/(2\lmax)$, whenever
$\lmin\leq\lambda\leq\lmax$, we have $\delta\lambda\leq 1/2$ which imply by \Cref{prop:clusterhierarchy} that a minimum proper cluster can be found either in a mirror graph or in the most-collapsed graph of the cluster hierarchy. 

Since every proper cut found by the algorithm lifts to a proper cut of $G$ of the same value, 
step~\ref{step:static6} returns the minimum proper cut.

The same argument implies that if $\lambda>\lmax$ thenevery positive cut in every mirror and contracted graph has value greater than $\lmax$, so the algorithm reports ``$\lambda>\lmax$''.
This concludes correctness.

\subsection{Decomposing Expanders}\label{subsec:clusterdecomposition}
In this subsection, we present an algorithm, called \Cref{alg:decomposingexpanders}, that implements Step~\ref{step:static2} in Algorithm~\ref{alg:StaticAlgorithm}. 
It takes as input an expander decomposition, and outputs a decomposition such that 
every cluster $C$ with $\boundary C \ge 3\lmax$ contains no $(1-\delta)$-boundary-sparse cut $S$ with $\boundary_C(S) \le \lmax$ and $\vol(S) \le \nu/4$.
It also maintains or instantiates an instance of the Mirror Cuts Data Structure (\Cref{alg:maintainmirrors}) for $G_{\P_1}$ by calling \UP when needed.

This algorithm is very similar to the one in~\cite{DBLP:conf/soda/El-HayekH025}, but works with a different data structure, described in \Cref{sec:datastructure}. 
We include the new analysis here for completeness.

Algorithm~\ref{alg:decomposingexpanders} takes as input an expander decomposition, initializes the data structures, and then 
repeatedly calls Algorithm~\ref{alg:subroutine} on clusters $C$ with $\boundary C\geq 3\lmax$ containing an unchecked vertex, until no such cluster remains.
Algorithm~\ref{alg:subroutine} performs the actual cut finding and graph cutting.

Each node stores a boolean value, which represents whether it  is \emph{checked} or \emph{unchecked}. Intuitively, node $v$ being checked means that LocalKCut has already been executed at $v$ and the cut-size of the returned cuts has already been taken into account, while being unchecked means that LocalKCut needs to be executed at $v$.
Algorithm~\ref{alg:decomposingexpanders} runs as subroutine Algorithm~\ref{alg:subroutine}  that takes a cluster decomposition, a cluster $C$ of that decomposition together with a set of unchecked vertices in $C$ as input and
(a) either cuts the cluster along a $(1-\delta)$-boundary sparse cut or (b) certifies that no cut is $(1-\delta)$-boundary sparse with $\boundary_C(S)\leq\lmax$ and $\vol_G(S)\leq\nu/4$.
The loop stops when every cluster of boundary at least $3\lmax$ has only checked vertices. Its correctness uses the extreme-set argument below without a lower bound on the internal minimum cut.
Our algorithm will maintain the following invariant:

\begin{restatable}{invariant}{cuttingisgood}\label{inv:cuttingisgood}
For every cluster $C$ 
    and every cut $S \subsetneq C$ such that $S$ is $(1-\delta)$-boundary-sparse in $C$, $\vol_G(S) \le \nu/4$, and $w(S, C\setminus S) \le \lmax$, there exists a node $v \in S$ such that $v$ is unchecked.
\end{restatable}

The goal of the algorithm is not to  miss any $(1-\delta)$-boundary-sparse cut. 
We use procedure LocalKCut to find such cuts. \emph{Checking node $v$} refers to executing LocalKCut with $v$ as starting point.
As we will show, it suffices to make sure that for every cut that might be boundary-sparse there is at least one node in the cut on which the subroutine LocalKCut is requested.%

Note that if a set $S \subseteq C$ has no edges leaving $C$, then $w(S, V \setminus C) = 0 \le w(S, C\setminus S)$ and, thus, $S$ cannot be $(1-\delta)$-boundary-sparse in $C$. Thus, vertices in $C$ that are not incident to a boundary edge of $C$ do not need to be checked in $C$, i.e., we do not need to mark them as unchecked. Hence, only vertices that are incident to a boundary edge are marked as unchecked, all others are marked as checked.

We call the decomposition of the vertex set after the algorithm terminates the \emph{pre-cluster decomposition}.

\begin{algo}[Decomposing Expanders]\label{alg:decomposingexpanders}
    Input: 
    \begin{itemize}
        \item an $(\alpha, \phi)$-boundary-linked expander decomposition $V_1, \dots, V_\ell$, specified by edge labels.
        \item Access to a LocalKCut instance on the graph where intercluster edges have been removed.
        \item The parameters $\lmax$, $\lmin$, $\nu$, $\delta$.
    \end{itemize}

\begin{enumerate}[noitemsep]
    \item Use the current partition $\C=\P_1$ initialized in Step~\ref{staticupdatepartition}.
    \item \label{step:de2}   Mark every node incident to an inter-expander edge as unchecked, and all other nodes as checked.
\item While there exists in $\C$ a cluster $C$ satisfying $\boundary C \ge 3\lmax$ and containing an unchecked vertex, we run the Find and Cut subroutine (\Cref{alg:subroutine}) on $C$, which might change $\C$.
\end{enumerate}
\end{algo}

\begin{algo}[Find and Cut Subroutine]\label{alg:subroutine}
Input: 
\begin{itemize}
    \item a pointer to a graph $G$, with a partition $\P_1$ of $G$ defined by a labeling of the edges.
    \item a pointer to a set $C\in \P_1$
    \item a set of unchecked vertices satisfying \Cref{inv:cuttingisgood}
    \item an instance of LocalKCut on $G$ where intercluster edges have been removed.
\end{itemize}

    \item\label{step:fc2}  For every unchecked vertex $v$ in $C$:
\begin{enumerate}[noitemsep]
    \item \label{step:fcl1} Query LocalKCut at $v$ and let $\mathcal S$ be the returned list of cuts.
    \item For every $S \in \mathcal{S}$:

    \label{step:fcl2b}
    Check if $S$ is $(1-\delta)$-boundary-sparse and $\vol_G(S) \le \nu/4$
    If so, cut the cluster along $S$ and run \textsc{UpdatePartition}.
    Since $G[S]$ is connected by \Cref{thm:localkcut}, this replaces $C$ in
    $\P_1$ by $S$ and the connected components of $G[C\setminus S]$.
    Both endpoints of each newly cut edge are marked as unchecked.
    The node $v$ remains unchecked. End the current call to \Cref{alg:subroutine}.
    \item \label{step:fcl3} 
    Mark the node $v$ as checked and move on to the next unchecked vertex in $C$.

\end{enumerate}
\end{algo}

\subsubsection{Correctness}

We need to show that 
 Invariant~\ref{inv:cuttingisgood} holds at the termination of \Cref{alg:decomposingexpanders}.
For that, we start by showing that the invariant holds before the while loop in Algorithm~\ref{alg:decomposingexpanders}, and that each step of Algorithm~\ref{alg:subroutine} which is called in the while loop of Algorithm~\ref{alg:decomposingexpanders} maintains   Invariant~\ref{inv:cuttingisgood}. 
Thus, the invariant holds after Algorithm~\ref{alg:decomposingexpanders} has terminated. As there are no unchecked nodes left in clusters $C$ with $\boundary C \ge 3\lmax$ at that point in time, it follows that every cluster $C$ with $\boundary C \ge 3\lmax$ contains no $(1-\delta)$-boundary-sparse cut $S$ with $\boundary_C(S) \le \lmax$ and $\vol_G(S) \le \nu/4$.

\begin{lemma}\label{lem:3.12}
    Right after Step~\ref{step:de2} in \Cref{alg:decomposingexpanders},  \Cref{inv:cuttingisgood} holds.
\end{lemma}

\begin{proof}
    Right  after Step~\ref{step:de2} every cluster is an expander in the expander decomposition. Thus,
    any cut $S$ in a cluster $C$  can only be $(1-\delta)$-boundary-sparse if it contains a node $v$ that is incident to an inter-expander edge, that is, if $w(S, V\setminus V_i) \neq 0$ as we have $(1-\delta) w(S, V\setminus V_i) > w(S, V_i\setminus S) \ge 0$, by the definition of boundary-sparsity.
     As all the nodes incident to all inter-expander edges were marked as unchecked in Step~\ref{step:de2}, \Cref{inv:cuttingisgood} holds.
\end{proof}

\begin{lemma}\label{lem:bsgood}
    Suppose we split a cluster $C$ along a $(1-\delta)$-boundary-sparse cut $C'$
    and take connected components on both sides of the cut. Marking both endpoints of
    each edge in $E(C', C\setminus C')$ as unchecked preserves \Cref{inv:cuttingisgood}.
\end{lemma}
\begin{proof}
    By symmetry it suffices to consider the connected components of $G[C']$.
    Let $D$ be such a component and let $S\subsetneq D$ be a
    $(1-\delta)$-boundary sparse cut in $D$ with $\vol_G(S)\le\nu/4$
    and $w(S,D\setminus S)\le\lmax$. Since there are no edges between
    $D$ and $C'\setminus D$, we have
    \[
        w(S,D\setminus S)=w(S,C'\setminus S),\qquad
        w(S,V\setminus D)=w(S,V\setminus C'),
    \]
    and $w(D\setminus S,V\setminus D)\le w(C'\setminus S,V\setminus C')$.
    Thus $S$ is also $(1-\delta)$-boundary sparse in $C'$, with the
    same cut-size and volume $\vol_G(S)$.

    Suppose for a contradiction that every vertex in $S$ is checked
    after the split. Since the split only marks endpoints as unchecked,
    every vertex in $S$ was already checked in $C$ and no edge joins
    $S$ to $C\setminus C'$.
    To achieve a contradiction we will show that $S$ must have been (i) a $(1-\delta)$-boundary-sparse cut in $C$, (ii) that $S$ has volume at most $\nu/4$, and (iii)  $w(S, C\setminus S) \le \lmax$. As, by assumption, \Cref{inv:cuttingisgood} was satisfied in $C$ before Step~\ref{step:fcl2b}, it follows that $S$ must have contained an unchecked vertex in $C$, leading to a contradiction. 
    
    It remains to show (i) to (iii).
    We first show (i). Recall that $C' \subset C$.
    Then we know that $w(S, C'\setminus S) = w(S, C\setminus S)$, as otherwise there would be an edge from a node in $S$ to a node in $C\setminus C'$. Thus $w(S, C \setminus S) = w(S, C' \setminus S)$ and $w(S, V\setminus C') = w(S, V\setminus C)$.
    Since $C'$ is a $(1-\delta)$-boundary-sparse cut in $C$, we have that $w(C', C\setminus C') \le (1-\delta) w(C\setminus C', V\setminus C) < w(C\setminus C', V\setminus C)$. 
    Also since $S$ is $(1-\delta)$-boundary sparse in $C'$, it holds that  $w(S, C'\setminus S)\le(1-\delta) w(C'\setminus S, V\setminus C')$.
    
    Therefore, 
    \begin{align*}
        w(S, C\setminus S) = w(S, C'\setminus S)&\le(1-\delta) w(C'\setminus S, V\setminus C')\\
        & \le (1-\delta)\PAR{w(C'\setminus S, V\setminus C) + w(C'\setminus S, C\setminus C')}\\
        &\le(1-\delta)\PAR{w(C'\setminus S, V\setminus C) + w(C', C\setminus C') } \\
        &< (1-\delta)\PAR{w(C'\setminus S, V\setminus C) + w(C\setminus C', V\setminus C)}\\
        &=(1-\delta)w(C\setminus S, V\setminus C) 
    \end{align*}
    Furthermore, since $S$ is $(1-\delta)$-boundary sparse in $C'$, it also holds that
    \begin{align*}
        w(S, C\setminus S) = w(S, C'\setminus S)&<(1-\delta) w(S, V\setminus C') = (1-\delta)w(S, V\setminus C)
    \end{align*}
    Thus $S$ is $(1-\delta)$-boundary sparse in $C$.

    We next show (ii). As $S \subset C' \subset C$, it follows that the volume of $S$ is the same, and thus, it is at most $\nu/4$. 

    Finally we show (iii). As there exists no edge from a node in $S$ to a node in $C \setminus C'$ it follows that $w(S, C'\setminus S) = w(S, C \setminus S)$ and, thus,
    $w(S, C\setminus S) =w(S, C'\setminus S)\le \lmax$.

    Thus (i) to (iii) hold, completing the proof of the lemma.
\end{proof}

\begin{lemma}\label{lem:updateissparse}
    On $\mathcal E_{\mathrm{LKC}}$, the permanent splits in \Cref{alg:refinebefore}
    preserve the pre-cluster conditions and \Cref{inv:cuttingisgood} whenever they hold on entry.
\end{lemma}
\begin{proof}
    By \Cref{lem:smallinternal,lem:refinecost}, each child is connected,
    remains in the same expander, and has boundary at most $6\lmax$.
    Thus both children satisfy Condition~\ref{hardcondition}.
    Each split is boundary sparse, so marking the endpoints of the cut
    edges preserves the invariant by \Cref{lem:bsgood}.
\end{proof}

\begin{lemma}\label{lem:3.13}
    Each execution of~\Cref{alg:subroutine}
    maintains \Cref{inv:cuttingisgood} on $\mathcal E_{\mathrm{LKC}}$.
\end{lemma}

\begin{proof}

\textbf{Step~\ref{step:fcl1}:}
Step~\ref{step:fcl1} of \Cref{alg:subroutine} neither affects the marking of vertices nor the cluster decomposition and, thus, does not affect \Cref{inv:cuttingisgood}.

\textbf{Step~\ref{step:fcl2b}:}
We will next show that the invariant is maintained in Step~\ref{step:fcl2b}. 
In Step~\ref{step:fcl2b} 
the subroutine cuts along a $(1-\delta)$-boundary-sparse cut and marks the endpoints of the new intercluster edges as unchecked. This preserves the invariant by \Cref{lem:bsgood}.

\textbf{Step~\ref{step:fcl3}:}
It remains to show that the invariant is maintained in Step~\ref{step:fcl3}. If this step is executed, (a) the status of only one node can change, namely the one of $v$ and (b) the execution of the for-loop for $v$ modified neither the cluster decomposition nor the status of any other unchecked node. Thus~\Cref{inv:cuttingisgood} continues to hold for all clusters that do not contain $v$. We need to argue that it also holds for the (unique) cluster $C_v$ that contains $v$.
For that, we will start by making the following claim, which is crucial to ensure that LocalKCut finds all the cuts necessary for our analysis:

Suppose that marking $v$ as checked violates the invariant for some set $S$, and that this is the first time the invariant is violated. Let $T\subseteq S$ be an inclusion-minimal boundary-sparse set satisfying the bounds of \Cref{inv:cuttingisgood}. Then $T$ must contain $v$ since $v$ is the only unchecked vertex in $S$, and the invariant was not previously violated by $T$. We now show the following claim

\begin{claim}\label{claim:bsc-bounded} %
    $T$ is $\gamma$-extreme in $G[C]$ for $\gamma=\frac{\lmin(1-\delta)}{2\lmax}$.
\end{claim}
\begin{proof}
    Suppose that $T$ is not $\gamma$-extreme. Then there eixsts a nonempty $T'\subsetneq T$ with 
    $$\boundary_C T' \le \gamma \boundary_C T \le \frac{(1-\delta)\lambda_{\min}}{2}$$
    Since $C$ is connected, both sides are proper cuts of $G$ and thus satisfy
    $$w(T',V\setminus C) + \boundary_C T' \ge \lambda_{\min}$$
    $$w(C\setminus T',V\setminus C) + \boundary_C T' \ge \lambda_{\min}$$
    Since $\boundary_C T' < (1-\delta)(\lambda_{\min} - \boundary_C T')$ for $\delta> 0$, it follows that $T'$ is boundary sparse, contradicting the minimality of $T$.
\end{proof}

Next, we show that $T$ is connected, since otherwise at least one of its components would be $(1-\delta)$-boundary sparse. 

\begin{claim}
    $T$ is connected.
\end{claim}
\begin{proof}
    Let $T_1,\ldots,T_k$ be the connected components of $G[T]$. Since
    $$\sum_i\boundary_C T_i=\boundary_C T<(1-\delta)\sum_i w(T_i,V\setminus C),
    $$
    there exists an $i$ such that
    
    $$\boundary_C T_i<(1-\delta)w(T_i,V\setminus C).$$
    Moreover,
    $$\boundary_C T_i\le\boundary_C T<(1-\delta)w(C\setminus T,V\setminus C)
    \le(1-\delta)w(C\setminus T_i,V\setminus C).
    $$
    Thus $T_i$ is boundary sparse, contradicting minimality.
\end{proof}

By \Cref{claim:bsc-bounded} and the choice of $\beta$, every nonempty
$T'\subsetneq T$ satisfies $\boundary_C T'\ge\boundary_C T/\beta$.
Also $\vol_{G[C]}(T)\le\vol_G(T)\le\nu/4<\nu$.
On $\mathcal E_{\mathrm{LKC}}$, the query at
$v$ therefore returns $T$. This applies to every eligible witness,
including one selected after the query.

Finally, if $T$ is located then the algorithm would split the cluster $C$ rather than marking $v$, giving a contradiction.

\end{proof}

Now we can finish the correctness proof.
\begin{lemma}\label{cor:3.15}
 It holds that
 (a) at the termination of \Cref{alg:decomposingexpanders} \Cref{inv:cuttingisgood} holds; 
 (b) the partition $\P_1$ computed by \Cref{alg:decomposingexpanders} satisfies that no  cluster $C$ with $\boundary C \ge 3\lmax$ contains a $(1-\delta)$-boundary-sparse cut of cut-size at most $\lmax$ and volume at most $\nu/4$ in $G$, and thus $\P_1$ is a pre-cluster decomposition.
\end{lemma}

\begin{proof}
    By \Cref{lem:3.12}, the invariant holds at the beginning of the while loop in \Cref{alg:decomposingexpanders}.

     We now have to show that the invariant holds until the end of the while loop.
     This is now immediate as the while loop is simply a call to \Cref{alg:subroutine}, and \Cref{alg:subroutine} does not affect the invariant by \Cref{lem:3.13}.
     
       The fact that the while loops in \Cref{alg:decomposingexpanders} ends when each cluster $C$ either satisfies $\boundary C <3 \lmax$ or contains no unchecked vertex, together with \Cref{inv:cuttingisgood}, concludes the proof.
      \end{proof}

\subsubsection{Bounding the number of inter-cluster edges}
This subsection is dedicated to the analysis of the number of inter-cluster edges in our final cluster decomposition, i.e., it proves \Cref{lem:numedges}.

\begin{proposition}
    \label{lem:numedges}
    Let $M$ be the number of inter-expander edges after the expander decomposition in \Cref{alg:StaticAlgorithm}.
    After Step~\ref{step:staticfragmenting} of \Cref{alg:StaticAlgorithm},
    $\P_2$ has $\tilde O(M/\delta^3)$ intercluster edges.
\end{proposition}

Consider the forest $F$ of permanent splits in $\P_1$, rooted at the initial expanders.
Its two kinds of splits are Find and Cut and \Cref{alg:refinebefore}.
Both are boundary sparse, by the test in Step~\ref{step:fcl2b} and by \Cref{lem:refinecost}, respectively.
Temporary splits by \textsc{Trim} affect only $\P_2$ and are counted separately.

\begin{lemma}\label{lem:boundariessmaller}
    Let $C$ be a node in $F$ split along $S$.
    Then we have that $\boundary C \ge \max\{\boundary S, \boundary (C\setminus S)\}+(\delta \lambda_{\min})/2$.
    In particular, every child $D$ of $C$ satisfies
    $\boundary D\le\boundary C-\delta\lmin/2$.
\end{lemma}

\begin{proof}
    Since $S$ is a $(1-\delta)$-boundary-sparse cut, we have that $$w(S, C\setminus S) \le (1-\delta)\min\{ w(S, V \setminus C), w(C\setminus S, V\setminus C)\},$$
    which implies that $w( C\setminus S, V\setminus C) > w( C\setminus S, S)$.
    As it holds that $w( C\setminus S, V\setminus C) + w( C\setminus S, S) = \boundary (C\setminus S) \ge \lambda_{\min}$, it follows that $w( C\setminus S, V\setminus C) \ge \frac {\lambda_{\min}} 2 $.
    
    The boundary-sparseness of $S$ also implies that $$\boundary S = w(S, V\setminus C) + w(S, C\setminus S) \le w(S, V\setminus C) + (1-\delta) w( C\setminus S, V\setminus C) = \boundary C - \delta w( C\setminus S, V\setminus C)$$ i.e., $$\boundary C \ge \boundary S +  \delta w( C\setminus S, V\setminus C) \ge \boundary S + \delta \lmin/2.$$

    The same bound holds by symmetry for $\boundary (C\setminus S)$.
    The boundaries of the connected components of either side of the cut sum to the boundary of that side, so the bound holds for every child.
\end{proof}
We count permanent splits in a way that also handles updates between rebuilds.
Recall from \Cref{lem:refinecost} that $\Delta=\lmin-2\floor{\lmax/\beta}$.

\begin{lemma}\label{lem:boundaries}
    Start with $M$ inter-expander edges. Consider any prefix before the next
    rebuild in which $\P_1$ only refines. Let $R$ count input edge updates
    and edges newly separated by forced refinements of the expander partition,
    with multiplicity. Suppose the global lower bound $\lmin$ holds at each
    algorithmic split. The cumulative number of edges made intercluster
    in $\P_1$, including the initial edges, is $O((M+R)/\delta)$.
    The number of splits by \Cref{alg:refinebefore} is $O((M+R)/(\delta\lmax))$.
\end{lemma}
\begin{proof}
    Consider the sums of $P(\boundary_G C)$ and $\Psi(\boundary_G C)$
    over $C\in\P_1$, where
    \[
        P(z)=\max\{0,z-2.1\lmax\},\qquad
        \Psi(z)=\lmax(4^{z/\Delta}-1)\quad(0\le z\le 6\lmax).
    \]
    Extend $\Psi$ linearly along its tangent at $6\lmax$.
    Both functions are convex, vanish at zero and have bounded slope,
    since $\Delta=\Omega(\lmax)$. Thus each initial sum is $O(M)$ and one
    edge update increases either sum by at most $O(1)$.
    For either function $f$, convexity and $f(0)=0$ give
    $\sum_i f(z_i)\le f(\sum_i z_i)$ for nonnegative $z_i$.
    When we refine $C$, the sum of the children's boundaries equals
    $\boundary_G C$ plus twice the number of newly separated edges.
    Thus either sum increases by at most $O(1)$ per newly separated edge.
    Separating disconnected components cuts no edges and cannot increase either sum.

    When Find and Cut splits $C$ along $S$, we have $\boundary_G C\ge 3\lmax$
    and $w(S,C\setminus S)\le\lmax$. Consider the two sides before taking
    connected components. If both $P(\boundary_G S)$ and
    $P(\boundary_G(C\setminus S))$ are positive, the drop in the sum of $P$
    is $2.1\lmax-2w(S,C\setminus S)\ge 0.1\lmax$. If just one is positive, the drop is at least
    $\delta\lmin/2$ by \Cref{lem:boundariessmaller}. If neither is positive,
    the drop is at least $0.9\lmax$. Thus each such split decreases the sum by $\Omega(\delta\lmax)$.
    A split by \Cref{alg:refinebefore} never increases this sum.
    The same calculation applies with two positive terms. In the other
    cases use that each child has smaller boundary than its parent.
    Consequently Find and Cut separates $O((M+R)/\delta)$ edges in total.

    For a split of $C$ by \Cref{alg:refinebefore}, $\boundary_G C\le 6\lmax$
    and both child boundaries are at most $\boundary_G C-\Delta$.
    By \Cref{lem:refinecost}, the drop
    in the sum of $\Psi$ is at least
    \[
        \Psi(\boundary_G C)-2\Psi(\boundary_G C-\Delta)
        =\lmax(4^{\boundary_G C/\Delta}/2+1)\ge \lmax.
    \]
    All other increases in this sum are bounded by $O((M+R)/\delta)$,
    including the contributions from Find and Cut. Nonnegativity bounds
    the number of these splits, each of which separates at most $\lmax$ edges.
\end{proof}

\begin{lemma}\label{lem:inter-clusteredges}
    In the static algorithm, $\sum_{C\in\P_2}\boundary_G C=\tilde O(M/\delta^3)$.
\end{lemma}
\begin{proof}
    Counting each crossing edge twice in \Cref{lem:boundaries} with $R=0$ gives
    $\sum_{C\in\P_1}\boundary_G C=O(M/\delta)$.
    By \Cref{thm:fragmenting}, each part of $\P_1$ gives at most
    $\tilde O(\delta^{-2})$ parts in $\P_2$, each of boundary at most its parent's.
    Summing proves the lemma and \Cref{lem:numedges}.
\end{proof}